\documentclass[a4paper,11pt]{article}
\usepackage{jheppub} 
\usepackage{lineno}
\usepackage{graphicx}
\usepackage{lipsum}
\usepackage{slashed}
\usepackage{amsmath}
\usepackage[normalem]{ulem}
\usepackage{enumitem}
\usepackage{mathtools}
\usepackage{bm}
\usepackage[all]{hypcap}
\usepackage{tikz}
\usepackage{tikz-feynman}
\usepackage{bbm}
\usepackage{xcolor}
\usepackage{subcaption}
\usepackage[font=footnotesize,labelfont=bf]{caption}
\usepackage{mathabx}
\usepackage{pifont}
\usepackage{multirow}
\usepackage{tablefootnote}
\usepackage{cleveref}

\def\xb{\overline{x}'}
\def\et{\tilde{\epsilon}}

\title{
Trigger Thresholds and Soft Objects
}

\author[a]{Guilherme Guedes} 
\emailAdd{guilherme.guedes@cern.ch}

\author[a]{and Matthew McCullough} 
\emailAdd{matthew.mccullough@cern.ch}

\affiliation[a]{Theoretical Physics Department, CERN, 1211 Geneva, Switzerland}

\abstract{We derive the analytic scaling governing kinematic detector acceptance for BSM signatures involving soft, large multiplicity, final states whose observable energy lies close to trigger thresholds.  We find that in many cases the acceptance is sensitive exponentially or polynomially, with large exponent, to low-energy trigger thresholds.  The consequence is that marginal advances in trigger thresholds can result in significant increases in BSM acceptance.}

\begin{document}
\preprint{CERN-TH-2026-284}

\maketitle
\flushbottom

\section{Introduction}
Since the beginning of Long Shutdown 3 all eyes look toward the HL-LHC.  The HL-LHC era promises an abundance of data, bringing with it significant challenges and opportunities to discover not only new physical phenomena, but phenomena beyond the Standard Model (SM) of particle physics.  Such a discovery would result from higher statistics combined with an improved understanding of SM backgrounds, particle detectors and data.  Regarding the latter, it is critical that we optimise data recording so that discoveries are not missed.

A considerable effort is underway to mitigate this outcome with significant upgrades planned to triggering systems and detectors more generally, in no small part made possible through the Next Generation Triggers (NGT) project at CERN.  It has been understood for some time that a significantly promising area concerns trigger thresholds.  A multitude of possibilities exist in which BSM physics could show up at colliders in such a way that collider objects, or collections of objects, are soft.  
Such scenarios can pose a significant challenge for detection since, even if the BSM events themselves are spectacular and very non-SM like, or if they give rise to a significant excess over backgrounds in some regions of phase space, if they cannot be triggered on they will be lost.  However, one cannot simply lower the trigger thresholds since this would open the floodgates to unmanageable quantities of information at rates that the experiments cannot store.

There is no objective metric with which to allocate plausibility to different BSM scenarios and their parameter ranges, so one cannot quantify the ground which will be covered with an exploratory programme in fundamental physics.  Nonetheless it is possible to develop a qualitative picture for the scale of opportunities which could be realised given some advance in triggering.  

In this work we demonstrate that, as a function of trigger threshold, there are broad classes of such soft BSM scenarios in which the number of detected events is very sensitive to triggering thresholds, either exponentially or as a high polynomial power of the threshold, in many cases proportional to $n$, the number of final state soft particles, or $2n$. The consequence of these scaling laws is that even modest triggering improvements can lead to very substantial improvements in discovery opportunity. This simple scaling is found in numerous BSM scenarios previously considered only with more involved simulation methods.  Importantly, here the scaling is robustly established in analytic terms, allowing for an improved qualitative and quantitative estimation of acceptance improvement in a wide variety of scenarios, bypassing the need for simulation.  Indeed, given that there is no preferred parameter space in these models, these analytical results allow for a broad study of the trigger acceptance of the model without having to employ the full simulation pipeline for each parameter point.

More specifically in Sec.~\ref{sec:derivation} we analytically derive the power-law scaling for decays of a heavy parent particle to effectively massless daughter particles, under reasonable assumptions including that of simplified single-object triggering, rather than correlated multi-object scenarios.  In Sec.~\ref{sec:models} we then sketch a selection of BSM scenarios to which one has significant threshold sensitivity, including comparison of analytic estimates with explicit simulation results.  We also present a new class of scenarios we believe has not been discussed in the literature which we denote `dark leakage'.  In Sec.~\ref{sec:conc} we conclude and look forward.

\section{General Argument}\label{sec:derivation}
Suppose a parent particle $X$ at rest decays through a contact interaction isotropically and democratically to $n$ states which are effectively massless with respect to their individual energy, of which one may be identified as a SM particle $S$.  Furthermore we assume for simplicity that the matrix element is constant.  Extension of our results to energy-dependent matrix elements is possible.  For instance, as greater mass dimension is added to the underlying interaction there will generically be greater powers of energy in the final distribution.

For large multiplicity final states displacement may become inevitable.  For instance, for an interaction of the form $\frac{g^{n-1}}{n! M_X^{n-3}} X \phi^n$ where $X$ is the parent particle and the $\phi$'s are effectively massless, one has a width
\begin{equation}
\frac{\Gamma_X}{M_X} = \frac{\pi}{n! (n-1)! (n-2)!} \left( \frac{g}{4 \pi} \right)^{2(n-1)}~~,
\end{equation}
which leads to
\begin{equation}
c \tau_X \approx 6\times 10^{-17} n! (n-1)! (n-2)! \left( \frac{\text{TeV}}{M_X} \right) \left( \frac{4 \pi}{g} \right)^{2 (n-1)}~ \text{mm}~~,
\label{eq:decaylength}
\end{equation}
which begins to exceed the mm scale even for strongly coupled UV-completions whenever $n \gtrsim 10$.  For alternative dynamics, such as cascade decays (which will be explored in the end of the section), the lifetime may be reduced; however it is worth keeping in mind the likelihood of displacement once multiplicities exceed this level.

Under these stated assumptions the energy distribution of $S$ is\footnote{On dimensional grounds the volume of phase space is $\text{V}_n \propto E_{CM}^{2 (n-2)}$.  Therefore, for a particle of mass $M_X$ decaying to a single visible particle of $E_S$ and $n-1$ unseen particles the phase space decomposes as $dV_n \propto E_S E_{CM}^{2 (n-3)} dE_S$ where $E_{CM}^{2} = (M_X-E_S)^2 - E_S^2$.}
\begin{equation}\label{eq:start}
\frac{dN}{dx} = c_n x (1-x)^{n-3}
\end{equation}
where $E_S = x M_X/2$, with $0 \leq x \leq 1$, $c_n=(n-1)(n-2)$ and $n\geq 3$.  For $n\geq4$ this distribution is peaked at 
\begin{equation}
E_{\text{Peak}} = \frac{M_X}{2 (n-2)} ~~,
\end{equation}
and, as one would expect for democratic isotropic decays, the average energy of $S$ is
\begin{eqnarray}
\langle E_S \rangle & = &  \frac{M_X}{2} \langle x \rangle \\
& = & \frac{M_X}{n} ~~.
\end{eqnarray}
The fraction of events with $x\geq 1-\epsilon$ is
\begin{equation}
N_{\epsilon} = \int^{1}_{1-\epsilon}  \frac{dN}{dx} dx = \epsilon^{n-2} \left(n (1-\epsilon)+2 \epsilon-1 \right) ~~.
\label{eq:unboost}
\end{equation}
Note that this expression does not assume small $\epsilon$, thus in all cases if the parent particle is effectively unboosted the number of potentially observable events scales polynomially with the detector low energy threshold, potentially with a very high power. This detector threshold, $x_c= (1-\epsilon)$, should be understood as the trigger threshold that experimental collaborations are working hard to decrease. Throughout this section we will derive equations similar to Eq.~\eqref{eq:unboost} for different observables which allow the estimation of the improvement in yield acceptance on signal number of events, $N_\epsilon$, given an improvement in trigger thresholds, without simulations. We believe this can enable a broad and systematic exploration of exotic signatures and a rough estimation of the benefit they stand to gain at HL-LHC.

\subsubsection*{$\bold{p_T}$}
Let us now consider the distribution of events in $p_T$.  In terms of $x_T=x\sin\theta$, with $\theta$ the angle between $S$ and the beam, the distribution can be obtained by projecting Eq.\eqref{eq:start} to the transverse plane, resulting in
\begin{equation}
\label{eq:dndxt1}
\frac{dN}{dx_T} = \frac{\Gamma(n)}{\Gamma\left(n-\frac{3}{2} \right)} \sqrt{\frac{\pi x_T}{2}} (1-x_T)^{n-5/2}  {}_2 F_1 \left(\frac{1}{2},\frac{1}{2};n-\frac{3}{2};\frac{x_T-1}{2 x_T} \right) ~~\,,
\end{equation}
where ${}_2 F_1(a,b;c,z)$ is the Gauss hypergeometric function.
Integrating over $1-\epsilon \leq x_T \leq 1$ we find
\begin{equation}
\label{eq:integrated_dndxt1}
N_{\epsilon_T} = \frac{\sqrt{\pi} \Gamma(n)}{2^{n-1} \Gamma\left(n-\frac{1}{2} \right)} \left(\epsilon_T (2-\epsilon_T) \right)^{n-3/2}  {}_2 F_1 \left(\frac{n-2}{2},\frac{n-1}{2};n-\frac{1}{2};\epsilon_T (2-\epsilon_T) \right) ~~.
\end{equation}
The asymptotic behaviour of the distribution at large $x_T \to 1$ is
\begin{equation}
\frac{dN}{dx_T} \propto (1-x_T)^{n-\frac{5}{2}} ~~,
\end{equation}
thus we have in the tail of the distribution
\begin{equation}
N_{\epsilon_T} ~ \propto ~ \epsilon_T^{n-\frac{3}{2}} ~~,
\label{eq:unboostpt}
\end{equation}
and so in the large-$n$ limit the sensitivity to a $p_T$ threshold also scales polynomially with $n$.\footnote{Note that this scaling was also derived in \cite{Giudice:2011ib}, although the focus in that work was on smaller final states of $n \sim 2-4$ such that the measured slope of the transverse missing mass could be used to determine the number of final state invisible particles.  Ref.\ \cite{Agashe:2012fs} is also relevant in this context.}

We may understand the origin of the fractional exponent qualitatively and with application to more general scenarios.  After projecting Eq.~\eqref{eq:start} from $x$ to $x_T$ we have that the differential distribution may be cast in the more general form
\begin{equation}
\label{eq:xTgeneral}
\frac{dN}{dx_T} ~ \propto ~ x_T \int_{\sin^{-1} x_T}^{\pi/2} \left(\sin \theta \right)^{-q} \left( 1-\frac{x_T}{\sin \theta} \right)^{p} d\theta ~~,
\end{equation}
where for this case $p=n-3$ and $q = 1$.  We keep the more general form for alternative applications.  In the limit $x_T \to 1$ the difference in integration limits becomes small, thus we make the change of variables $\sin \theta = 1-\et$, for which the integral becomes
\begin{equation}
\frac{dN}{dx_T} ~ \propto ~ \frac{x_T}{2} \int^{1-x_T}_{0} \frac{1}{\sqrt{\et}} \frac{\left(1-\et \right)^{-q}}{ \sqrt{2-\et}} \left( 1-\frac{x_T}{1-\et} \right)^{p} d\et ~~.
\end{equation}
Rewriting $1-x_T=\epsilon_T$ and  Taylor expanding the integrand, since throughout the integration region over $\et$ is small, results in
\begin{eqnarray}
\label{eq:xTscaling}
\frac{dN}{dx_T} & ~ \propto ~ & x_T  \int^{\epsilon_T}_{0} \frac{d\et}{\sqrt{\et}} (\epsilon_T-\et)^p  ~~, \nonumber \\
 & ~ \propto ~ & x_T (\epsilon_T)^{p+\frac{1}{2}} ~~\,,
\end{eqnarray}
and thus
\begin{equation}
N_{\epsilon_T} ~ \propto ~ \epsilon_T^{p+\frac{3}{2}} ~~.
\end{equation}
We may generalise the form of phase space integral further to
\begin{equation}
\label{eq:Gform}
    \frac{dN}{dx_T} \,\propto \,x_T \int d \Omega\,\frac{1}{G^q} \left(1-\frac{x_T}{G}\right)^{p} \Theta (G-x_T)\,,
\end{equation}
where now $x_T$ is a placeholder for some observable which depends on phase space angular distributions, but may no longer specifically be the $x_T$ defined as the transverse momentum of a single observable particle, $\Omega$ is some angular volume and $G$ a function of some of the angles to be integrated over. We will see that a number of applications fall into this form, with the ultimate exponent depending on the angular nature of the phase space boundary.

\emph{$G^{\text{Max}}$ at angular extremum:}
As a cut approaches a kinematic limit of phase space the range of angles over which the visible final state passes a threshold is equivalently reduced.  If the kinematic boundary lies at an extremum of $G$ in this vicinity of phase space we may approximate $G \approx G^{\text{Max}}-\frac{1}{2}\sum_i^{N_\theta} \alpha_i \theta_i^2$ where the $\theta_i$ are all the angles involved and no linear terms exist near the extremum.  As a result we have that, across the integration region, $\sum_i^{N_\theta} \alpha_i \theta_i^2 \lesssim \epsilon_T $ and hence $\int \prod_i^{N_\theta} d\theta_i \propto \epsilon_T^{{N_\theta}/2}$ if each $\theta_i^2$ is bounded by $\epsilon$.  Ultimately this implies that
\begin{equation}
\label{eq:extremum}
 \frac{dN}{dx_T} ~\propto ~ \epsilon_T^{p+N_\theta/2} ~~\Rightarrow ~~ N_{\epsilon_T} ~ \propto ~ \epsilon_T^{p+1+{N_\theta}/2} ~~.
\end{equation}

\emph{$G^{\text{Max}}$ not at angular extremum:}
In the case that the kinematic limit is not at an extremum of $G$ then we may approximate $G \approx G^{\text{Max}}-\sum_i^{N_\theta} \alpha_i \theta_i$.  Following the same logic as before we have that $\int \prod_i^{N_\theta} d\theta_i \propto \epsilon_T^{N}$ if each $\theta_i$ is bounded by $\epsilon_T$. Ultimately this implies that
\begin{equation}
 \frac{dN}{dx_T} ~\propto ~ \epsilon_T^{p+{N_\theta}} ~~\Rightarrow ~~ N_{\epsilon_T} ~ \propto ~ \epsilon_T^{p+1+{N_\theta}} ~~.
\end{equation}

\subsubsection*{Boosted Parent}
Suppose now that the parent $X$ has been produced with some boost factor $\gamma = E_X / M_X$.  The energy and angular distributions are
\begin{equation}
\label{eq:boosted}
\frac{dN}{dx' d\cos \theta'} = \frac{c_n}{2} x' \left (1-\gamma (1-\beta \cos \theta' ) x' \right)^{n-3}
\end{equation}
where $\theta'$ is the angle between $S$ and the $X$ direction of travel in the lab frame and $0 \leq x' \leq 1/(\gamma (1-\beta \cos \theta'))$.  In this case the average energy of $S$ is \begin{eqnarray}
\langle E'_S \rangle & = &  \frac{M_X}{2} \langle x' \rangle \\
& = & \gamma \frac{M_X}{n} ~~.
\end{eqnarray}
Considering the lab frame energy distribution under the assumption that the boosted parents are produced isotropically.  Care must be taken to integrate over physical angles, giving rise to
\begin{equation}
\frac{dN}{dx'} =  \frac{\xb (n-1)}{\xb^2-1} \begin{cases}
  \left(1-\frac{x'}{\xb}\right)^{n-2} -(1- x' \xb)^{n-2} & 0 \leq x' < \frac{1}{\xb} \\
   \left(1- \frac{x'}{\xb} \right)^{n-2} & \frac{1}{\xb} \leq x' < \xb
\end{cases}
\label{eq:distboostn1}
\end{equation}
where the parameter $\xb$, which encodes the maximum possible lab frame energy, is defined through
\begin{equation}
\beta =  \frac{\xb^2-1}{\xb^2+1} \qquad , \qquad \gamma = \frac{\xb^2+1}{2 \xb} ~~,
\end{equation}
with $\xb\geq 1$.  Now suppose there is some low energy detector threshold $x'_c = (1-\epsilon) \xb$, such that only events above this threshold are collected.  Furthermore, suppose that this cut lies in the tail of the distribution, such that the majority of events are lost due to the cut, and $x'_c>1/\xb$.  The resulting integrated distribution is
\begin{equation}
N_{\epsilon} = \int^{\xb}_{x'_c}  \frac{dN}{dx'} dx' = \frac{\epsilon^{n-1}}{1-\frac{1}{\xb^2}} ~~.
\label{eq:boostintegral}
\end{equation}
Thus we see again that the fraction of accepted events has a power-law dependence on the low energy threshold cut which need not be in the tail.  In the boosted case the exponent is one greater than in the unboosted case.

On the other hand, for a lower energy threshold $x'_c< 1/\xb$ one has
\begin{equation}
N_{\epsilon} = \int^{\xb}_{x'_c}  \frac{dN}{dx'} dx' = \frac{1}{\xb^2-1} \left(\xb^2 \epsilon^{n-1}- \left(1 - \xb^2 \left(1-\epsilon) \right) \right)^{n-1} \right) ~~.
\end{equation}
Thus even in this case the scaling with at most $\epsilon^{n-1}$ persists, with the unboosted limit of Eq.~\eqref{eq:unboost} recovered as one approaches $\xb\to 1$. 

This result could also be obtained by recasting the distribution in the form of~\eqref{eq:Gform} with $G=1/(\gamma(1-\beta \cos \theta'))$ and noting that the maximum value of G is not a stationary point.

\subsubsection*{Impact of PDFs}
Realistic production of the heavy particle X in a hadron collider would be subject to the effects of the parton distribution functions (PDFs).  In the case of multiple parents the PDFs would govern the boosts with which X would be produced. For a fixed boost of one parent $X$, the power-law derived in the previous section would hold, $N\propto\epsilon^{n-1}$. However, for each different boost, $\bar{x}'$ will also be different. 

Let us define a maximum boost, with which $X$ can be produced, $\gamma_{\mathrm{max}}$, which corresponds to a $\bar{x}'_{\mathrm{max}}$. Defining $\epsilon$ as the distance to $\bar{x}'_{\mathrm{max}}$, only boosts resulting in $\bar{x}' > \bar{x}'_{\mathrm{max}} - \epsilon$ will be relevant. The distribution is then given by
\begin{equation}
    \frac{dN}{dx'} \propto \int^\epsilon_0 f(\delta) (\epsilon-\delta)^{n-2} d\delta\,,
\end{equation}
where $\delta\equiv\bar{x}'_{\mathrm{max}} - \bar{x}'$. 
Taking $f(\delta)$ constant for now, approximating the PDF over the small window where $X$ production is possible, this results in an extra power in the $\epsilon$ power-law. More generally, $f(\delta)\,\propto\,\delta^b$ will always result in a steeper power-law behaviour for $N_\epsilon\propto\epsilon^{n+b}$.

\subsubsection*{Boosted Parent $\bold{p_T}$}
To account for a general boost, observed in the lab frame, we define the angle $\theta'$ as the polar angle between S and X, $\phi$ as the azimuthal angle of S around X. $\Theta$ is the angle between X and the beam axis and $\psi$ angle between S and the beam axis. With this, $x_T=x' \sin\psi$ and $\sin\psi=\sqrt{1-(c_\Theta c_\theta+s_\Theta s_\theta c_\phi)^2}$, where $s_\theta\equiv \sin\theta$, $c_\theta\equiv \cos\theta'$. The distribution will then be given by
\begin{equation}
\label{eq:boostedparent}
    \frac{dN}{dx_T} ~ \propto ~ \int dx'\int d\cos \theta' \int d\phi \frac{c_n}{2} x' \left (1-\gamma (1-\beta \cos \theta' ) x' \right)^{n-3} \delta(x_T-x' s_\psi)\,.
\end{equation}
Integrating in $x'$ results in $x'=x_T/s_\psi$ and
\begin{equation}
\label{eq:fullpt}
    \frac{dN}{dx_T} ~ \propto ~ \frac{c_n}{2} x_T  \int d\cos \theta' d\phi \frac{1}{s^2_\psi}\left (1-\frac{x_T}{G}\right)^{n-3} \Theta(G-x_T)\,,
\end{equation}
where $G=s_\psi/(\gamma(1-\beta\cos\theta'))$. The heaviside function follows simply from the requirement that $1-\gamma(1-\beta\cos\theta)x'>0$. Now we are back into a form that we can inspect to study the tail behaviour of this distribution. The same exercise can be performed and we find $dN/dx_T\propto\epsilon^{n-2}$, $N\propto\epsilon^{n-1}$, as the maximum of G lies within the kinematic limits, hence we can follow Eq.~\eqref{eq:extremum}. For $\Theta=0$, this would correspond to a longitudinal boost, and $G$ would no longer depend on $\phi$ recovering Eq.~\eqref{eq:unboostpt}.

\subsubsection*{Multiple Visible Particles}
Suppose the parent particle $X$ decays at rest isotropically and democratically to $n$ massless states, of which now $n_S$ are visible, collectively still denoted $S$.  The invisible subsystem thus contains $n_I = n-n_S$ particles.  The visible energy is
\begin{equation}
    E_S = \frac{M_X^2 + M_{S}^2 - M_{I}^2}{2 M_X}
    \quad \Longrightarrow \quad
    x = 1 + \frac{M_{S}^2 - M_{I}^2}{M_X^2}.
    \label{eq:Ev2}
\end{equation}
Note that now there are configurations in which $M_{I}^2\to 0$ and the visible particles carry all of the parent energy, thus $0 \leq x \leq 2$, in contrast to the scenario with a single visible particle.

The $n$-body phase space factorises as
\begin{equation}
    d\Phi_n(M_X^2) ~ \propto ~
    dM_{S}^2\,dM_{I}^2\;
    d\Phi_2(M_X^2; M_{S}^2, M_{I}^2)\;
    d\Phi_{n_S}(M_{S}^2)\;
    d\Phi_{n_I}(M_{I}^2) ~~.
    \label{eq:fact}
\end{equation}
The two-body decomposition integrates to
\begin{equation}
\int d\Phi_2(M_X^2; M_{S}^2, M_{I}^2) ~ \propto ~ \frac{\lambda^{1/2}(M_X^2, M_{S}^2, M_{I}^2)}{M_X^2} ~~,
\end{equation}
where $\lambda$ is the K\"all\'en function, and one has $\int d\Phi_k(M^2) \propto M^{2 (k-2)}$ for $k$ massless particles in a system of mass $M$.  We arrive at
\begin{equation}
    \frac{dN}{dM_S^2\, dM_I^2}
    ~ \propto ~
    \lambda^{1/2}(M_X^2, M_{S}^2, M_{I}^2)
    M_S^{2 (n_S-2)}
    M_I^{2 (n_I-2)} ~~.
    \label{eq:joint}
\end{equation}

\begin{figure}[t!]
\begin{center}
\includegraphics[width=0.6\textwidth]{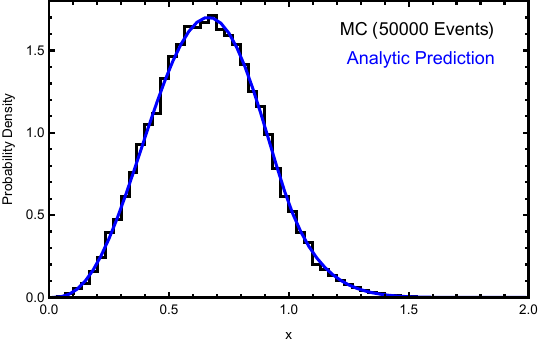} 
\caption{\label{fig:np2n6} Monte Carlo distribution obtained with \texttt{MadGraph5\_aMC@NLO}~\cite{Alwall:2014hca} for a heavy scalar ($M_X = 1$ TeV) decaying to two visible massless scalars and four massless dark scalars, confirming the analytic distribution of Eq.~\eqref{eq:analyticmultiple}.} 
\end{center}
\end{figure}

Considering \eqref{eq:Ev2} we may change variables such that

\begin{eqnarray}
    \frac{dN}{dx} ~ & \propto & ~ \int dM_S^2 \;
    \lambda^{1/2}\!\left(M_X^2, M_S^2,\, M_S^2 + M_X^2(1-x)\right)
    M_S^{2 (n_S-2)}
    \left[M_S^2 + M_X^2(1-x)\right]^{n_I-2} \nonumber \\ 
    &  \propto & ~ \int^{M_X^2 x^2/4}_{\text{max(0,x-1) }M_X^2} dM_S^2 \sqrt{x^2 M_X^2-4 M_S^2} 
     \left[M_S^2 + M_X^2(1-x)\right]^{n_I-2} M_S^{2 (n_S-2)}
    \label{eq:dNdx}
\end{eqnarray}
Performing this integral we arrive at
\begin{equation}\label{eq:analyticmultiple}
\frac{dN}{dx} ~ \propto ~ (2-x)^{2 n_I-1} x^{2 n_S-1}
\begin{cases} 
\frac{(n_I -2)!}{x^3} {}_2 F_1 \left(\frac{3}{2},2-n_S,\frac{1}{2}+n_I, \frac{(2-x)^2}{x^2} \right) ~~,~~ x > 1 \\
~~~~~~~ x\to2-x ~~,~~ n_I \leftrightarrow n_S  \qquad \qquad ~~,~~ x \leq 1
\end{cases}
\end{equation}
where the hypergeometric function is regularised. The lower branch is symmetric under exchange of the visible and invisible systems. Since the hypergeometric function approaches a non-zero constant for vanishing argument, as $x\to 2 - \epsilon$ we have
\begin{equation}\label{eq:multi}
N_\epsilon ~ \propto ~ \epsilon^{2 n_I} ~~,
\end{equation}
somewhat in analogy with the previous examples.  The origin of the scaling is evident from Eq.~\eqref{eq:analyticmultiple}.  In the limit where one is in the tail of the distribution $x\to 2$ and the phase space factor for the invisible particles vanishes, as all energy has gone into the visible state,  
explaining the ultimate scaling seen in the integrated distribution and lack of dependence on the visible state number of particles.  This is not surprising, since one may treat the sum of all visible particles as one massive particle, with varying mass.  In this way we see that the case of one visible particle is rather special and so, in general, one expects even steeper scaling in the tail of the phase space distribution.  In Fig.~\ref{fig:np2n6} the shape of the analytic distribution is compared to Monte Carlo for $n_S = 2, n_I = 4$, confirming the analytic result.

The generalisation of this result for the total visible transverse momentum distribution\footnote{Being the net visible transverse momentum the magnitude of the vector sum of all visible transverse momentum vectors.} is straightforward. With $x_T\equiv2|\overrightarrow{p_{T,S}}|/M_X$, with $|\overrightarrow{p_{T,S}}|$ the magnitude of the transverse momentum of the visible system, the distribution of this variable will be relevant for triggers and analysis targeting the missing transverse momentum variable. Integrating over both $x$ and $m_S^2$ the $x_T$ distribution, defined such that $0 \leq x_T \leq 1$, is given by
\begin{equation}
    \frac{dN}{dx_T}
    ~ \propto ~ \int dM_S^2 dx \; \frac{dN}{dM_S^2\, dM_I^2} \;
    \frac{x_T}{\sqrt{x^2 - \frac{4 M_S^2}{M_X^2}}\,\sqrt{x^2 - x_T^2 - \frac{4 M_S^2}{M_X^2} }} ~~.
    \label{eq:dNdxT_general}
\end{equation}
where in the integration one has
\begin{equation}
    0 \leq \frac{M_S^2}{M_X^2} \leq  1 - x_T \qquad, \qquad \sqrt{\frac{4 M_S^2}{M_X^2} + x_T^2} \leq x \leq \frac{M_S^2}{M_X^2} + 1 ~~.
\end{equation}
The $x$ integral results in
\begin{eqnarray}
\frac{dN}{dx_T}
    & ~\propto ~ & x_T \int_0^{(1-x_T) M_X^2}  M_S^{2 (n_S-2)} \left(\frac{4 M_S^2}{M_X^2} + x_T^2 \right)^{\frac{1-n_I}{2}} \left( \left(\frac{M_S^2}{M_X^2}-1\right)^2 - x_T^2 \right)^{\frac{2 n_I-3}{2}} \nonumber \\
   & &  {}_2 F_1 \left(\frac{n_I-1}{2},\frac{n_I-1}{2},\frac{2 n_I-1}{2}, \frac{x_T^2 - \left(\frac{M_S^2}{M_X^2}-1\right)^2}{\frac{4 M_S^2}{M_X^2} + x_T^2} \right) dM_S^2~~,
\end{eqnarray}
where again the function is regularised.  For specific $(n_S, n_I)$ one can solve this analytically.  We may express this distribution analytically as
\begin{eqnarray}
\frac{dN}{dx_T} & ~ \propto ~ & \sum_{i=0}^{n_S-2} \sum_{j=0}^{n_I-2} (-1)^j \binom{n_S-2}{i} \binom{n_I-2}{j} B(n_S+i+j-1,n_I-1) \nonumber \\
& & \sum_{k=0}^{\kappa_{ij}} (-1)^k \binom{\kappa_{ij}}{k} x_T^{n_S+k-i} \times B_I\left(1-x_T^2,\frac{1}{2},\frac{i+1-n_S-k}{2} \right) ~~,
\end{eqnarray}
where $B$ ($B_I$) is the (unregularised incomplete) Euler $\beta$-function and $\kappa_{ij} = n_S+n_I+i+j-3$.

\begin{figure}[t!]
	\centering
	\begin{subfigure}{0.45\linewidth}
		\includegraphics[width=\linewidth]{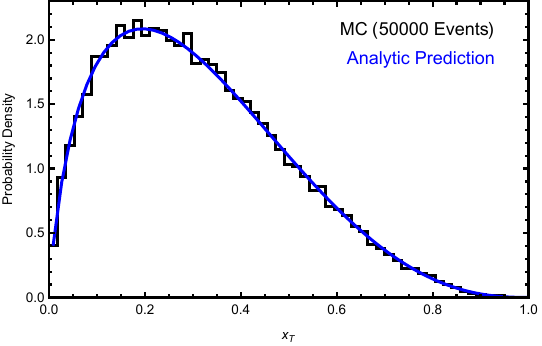}
	\end{subfigure}
	\begin{subfigure}{0.45\linewidth}
		\includegraphics[width=\linewidth]{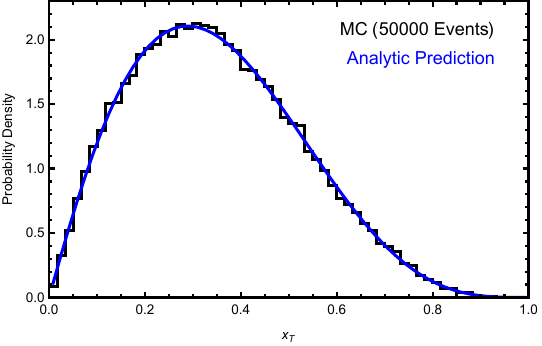}
	\end{subfigure}
	\caption{Monte Carlo distribution obtained with \texttt{MadGraph5\_aMC@NLO}~\cite{Alwall:2014hca} of the transverse momentum of the visible sector from a heavy scalar  ($M_X = 1$ TeV) decaying to one (two) visible massless scalars and four massless dark scalars in the left (right) panel.}
	\label{fig:subfigures2}
\end{figure}
This is demonstrated in Fig.~\ref{fig:subfigures2}.  The specific functional form here is not tremendously important, however we may extract the behaviour near the threshold $\epsilon_T = 1-x_T$ which we find to be
\begin{equation}
N_{\epsilon_T} ~ \propto ~ \epsilon_T^{n-3/2} ~~.
\label{eq:etmultiple}
\end{equation}
Note that this is in contrast to Eq.~\eqref{eq:multi} for the total visible energy, which depends only on $n_I$.  The scaling is understood as the integrand factor $M_S^{2 (n_S-2)}$ is bounded above by $(1-x_T)^{n_S-2}$ and the other factor by $(1-x_T)^{n_I-3/2}$, whereas the other factors do not vanish in the $x_T \to 1$ limit.

\subsubsection*{$\bold{H_T}$}\label{sec:HT} 
\begin{figure}[t!]
	\centering
		\includegraphics[width=0.6\linewidth]{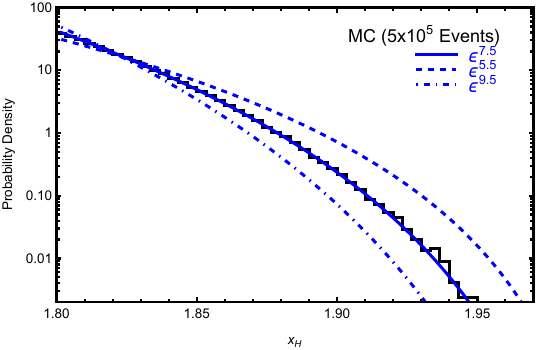}
	\caption{Tail of the Monte Carlo distribution of the visible sector $H_T$ from a heavy scalar  ($M_X = 1$ TeV) decaying to two visible massless scalars and four massless dark scalars. The MC sample is generated with a cut on $H_T>900$~GeV to guarantee enough statistics in the tail.}
	\label{fig:HT}
\end{figure}

The previous result was derived for the vector sum of transverse energy fraction. But a quantity that is usually considered in collider searches is the scalar sum of transverse energy, $H_T\equiv \Sigma_{i\in S} |\overrightarrow{p_{T,i}}|$. Defining $x_H\equiv 2H_T/M_X$, which spans the same range $0\le x_H\le 2$ as $x$, we therefore have exactly
\begin{equation}
x_H=\frac{2}{M_X}\sum_{i\in S}E_i\sin\theta_i
=\underbrace{\frac{2}{M_X}\sum_{i\in S}E_i}_{x}\;\times\;\underbrace{\frac{\sum_{i\in S}E_i\sin\theta_i}{\sum_{i\in S}E_i}}_{\mathcal S}\,,
\label{eq:ht}
\end{equation}
where we rewrite $x_H=x\mathcal{S}$ to make the change from $dN/dx$ to $dN/dx_H$ clearer, and where $\theta_i$ is the angle of each particle in reference to the beam axis. Indeed, starting from Eq.~\eqref{eq:dNdx} before integrating the internal degrees of freedom of the visible system, and focusing already on the $x\rightarrow2$ behaviour, we get
\begin{equation}
\frac{dN}{dx_H}\propto\int dx \left(1-\frac{x}{2}\right)^{2n_I-1}\int d\Phi_S(M_X^2) \delta(x_H-x\mathcal{S})\,,
\label{eq:dNdxh}
\end{equation}
where we wrote the internal configuration of the visible sector as just a function of $M_X^2$ because as $x\rightarrow 2$, $M_S^2\rightarrow M^2_X$ and the system is at rest allowing for the factorization of the integrals. We can rewrite Eq.~\eqref{eq:dNdxh} in the form of Eq.~\eqref{eq:Gform} after integrating over $x$:
\begin{equation}
    \frac{dN}{dx_H}\propto \int d\Phi_S(M^2_X) \frac2G\left(1-\frac{x_H}{G}\right)^{2n_I-1} \Theta(G-x_H)\,,
    \label{eq:dndxhingform}
\end{equation}
where $G=2\mathcal{S}$ and the Heaviside function arises from the constraint $x<2$. $G$ will depend on one angle per visible particle, $\theta_i$ as can be seen in $\mathcal{S}$ definition, which will be integrated over when the internal configuration of the visible system is integrated. However, there is one overall constraint as we approach $x\rightarrow2$ as the visible system is produced at rest and therefore, given massless visible particles, $\Sigma_{i\in S}E_i\cos\theta_i=0$. So $G$ will depend in $n_S-1$ angles, resulting, from Eq.~\eqref{eq:extremum} in $N_{\epsilon}\propto\epsilon^{2n_I+\frac{n_S-1}{2}}$. We show this tail behaviour in a Monte Carlo sample in Fig.~\ref{fig:HT}, where a generator cut was imposed on $H_T>900$~GeV, with $H_T$ the scalar sum of the visible particles $|p_T|$; the analytical lines represent different power-law behaviours $dN/dx_{H_T}\propto A\epsilon^n$, where $A$ is a normalization factor to give the same histogram area as the MC sample. The exponent $n=7.5$ is the one derived in Eq.~\eqref{eq:dndxhingform} for $n_I=4$ and $n_S=2$. Other exponents are also shown to illustrate explicitly that they are a worse representation of the data than the derived $n=7.5$.

\subsubsection*{Boosted parent}
Finally we generalise the multiple visible particles case for a boosted parent.  Following the same procedure as for a single visible particle, we boost the rest-frame distribution, Eq.~\eqref{eq:dNdx}, at fixed $x$ and $M_S$ with the same convention for $x'$ and $\xb$, we find
\begin{equation}
\frac{dN}{dx'} ~ \propto ~ \frac{\xb}{\xb^2-1} \int dm_S^2 dx \left[m_S^2 + M_X^2(1-x)\right]^{n_I-2} m_S^{2 (n_S-2)} ~~,
\end{equation}
where the integration region is defined by
\begin{equation}
\text{Max} (0,x-1)\leq \frac{m_S^2}{M_X^2} \leq \frac{\xb}{(\xb^2-1)^2} \left(x' \xb-x \right) \left(x \xb-x' \right) ~~,
\end{equation}
and

\begin{equation}
x_{min}=
\begin{cases}
    \frac{x'}{\xb} \,,& x'\leq \xb\\
    1+x' \xb-\xb^2\,,& x'\geq\xb
\end{cases}
\qquad
x_{\max}=
\begin{cases}
\;x'\xb, & x'\le 1/\xb\\
\; 1+\frac{x'}{\xb}-\frac{1}{\xb^2}, & x'\ge 1/\xb
\end{cases}
\label{eq:boundaries}
\end{equation}

where $x' \leq 2 \gamma$.  Integrating down to $x' = 2 \gamma (1-\epsilon )$ one finds
\begin{equation}
N_{\epsilon} ~ \propto ~ \epsilon^{2 n_I} ~~,\label{eq:HTfit}
\end{equation}
where the boost has not changed the scaling relative to the unboosted case of Eq.~\eqref{eq:multi}.

\subsubsection*{Decay chain}
So far we have considered that the heavy particle decays through a non-renormalizable portal. This limits the number of final state particles that a prompt signal can result as discussed before, see Eq.\eqref{eq:decaylength}. Other model-building ideas, such as those in Refs.~\cite{DAgnolo:2019cio,DAgnolo:2025cxb}, consider renormalizable models with multiple scalars, where the heavier one decays through trilinear interactions in a $M$-step decay chain, resulting in $2^M$ final state particles.

To study the kinematics of this process, we will consider all daughter particles to be massless (in comparison with the decaying particle) and each decay step to be isotropical in the rest frame of the parent. For a particle at rest, the decay products will have half of its energy; for an ultra-relativistic particle, the fraction of energy for each daughter, $x_d$ is given by $x_d = 1/2 (1+\cos\theta)$, with $\theta$ the angle between the parent's and daughter's motion, and is therefore uniform in $[0,1]$. 

Consider a two-step decay of an ultra-relativistic particle; the fraction of energy of the final stage daughters is the product of the fractions in each step, $x_d = x_1 x_2$, where $x_i$ is the fraction of energy of a daughter particle in the $i$-th step. In this case, the energy distribution for each of the daughter particles is given by
\begin{equation}
    \frac{dN_2}{dx}=\int_0^1 dx_1\int_0^1 dx_2 \frac{dN_1}{dx_1} \frac{dN_1}{dx_2} \delta(x-x_1x_2)=\ln(1/x)\,,
\end{equation}
where $dN_i/dx$ corresponds to a daughter's energy fraction for an $i$-th step decay chain. For $M$ steps,\footnote{This expression also appears in \cite{Mardon:2009rc} concerning DM annihilation and indirect detection.}
\begin{equation}
\label{eq:ultragen}
    \frac{dN_M}{dx}=\frac{1}{(M-1)!}\ln^{M-1}\left(\frac{1}{x}\right)\,.
\end{equation}

Considering the initial heavy particle, $S$ at rest, given that the first step divides $E_S$ in two, the final distribution in $S$ rest frame is given by:
\begin{equation}
\label{eq:decaychainM}
        \frac{dN_M}{dx}=\frac{2}{(M-2)!}\ln^{M-2}\left(\frac{1}{2x}\right)\,,
\end{equation}
with $0\leq x\leq1/2$. The tail behaviour is therefore $dN/dx \propto \epsilon^{M-2}$ and the number of events above a certain threshold is $N_\epsilon\propto \epsilon^{M-1}$.

For a specific boost of $S$, $\beta$, the fraction in the first step is now given by $x_1$ and results in
\begin{equation}
\label{eq:decaychainMboosted}
    \frac{dN_M}{dx'}=\frac{1}{\beta}\int^{(1+\beta)/2}_{\mathrm{max}(x',\,(1-\beta)/2)} dx_1 \frac{1}{x_1} \frac{dN_{M-1}}{dx}\left(\frac{x'}{x_1}\right)\,,
\end{equation}
with the tail behaviour of $N_\epsilon \propto\epsilon^{M}$, same as \eqref{eq:ultragen}.

The rest frame distribution can be projected onto the transverse plane
\begin{equation}
    \frac{dN_M}{dx_T}=\int_{x_T}^{1/2} dx \frac{dN_M}{dx} \frac{x_T}{x\sqrt{x^2-x_T^2}}\,,
\end{equation}
resulting in $N_\epsilon \propto\epsilon^{M-1/2}$.

We can use the general formalism of Eq.~\eqref{eq:extremum} to derive the behaviour in the case of a transverse boost to the mother particle. Starting from Eq.~\eqref{eq:boostedparent} and rewriting the expression into the form of~\eqref{eq:Gform} in the tail limit
\begin{align}
    \frac{dN_M}{dx_T'}\propto&\int dx'd\cos\theta d\phi\frac{1}{\gamma(1-\beta\cos\theta)} \ln^{M-2}\left(\frac{1}{2\gamma(1-\beta\cos\theta) x'}\right)\delta(x_T-x's_\psi)\nonumber\\
    &\simeq\int d\cos\theta d\phi\, \frac{G}{s^2_\psi} \left(1-\frac{x'_T}{G}\right)^{M-2} \Theta(G-x_T')
\end{align}
where $G=s_\psi/(2\gamma(1-\beta\cos\theta)$. For a transverse boost, $G$ is quadratic in both angles and therefore, from Eq.~\eqref{eq:extremum}, the tail power-law is given by $N\propto \epsilon^{M-2+1+2/2}=\epsilon^{M}$.

\subsubsection*{General Discussion}
In general we see that for a relatively unboosted heavy parent particle $X$ decaying democratically to a large number $n$ of effectively massless daughter particles the sensitivity to detector thresholds based on the observed energy will typically be polynomial with exponent close to $n$ for one visible particle, and $2 n_I$ for more.  For detector thresholds depending on the total transverse energy the scaling is typically a polynomial with exponent close to $n$. 

There is a further point to be made on the derived results. For the multiple particle transverse momentum distribution, the endpoint corresponds to the limit when both the visible and invisible systems become massless, with the visible system having the maximum momentum $M_X/2$. As such, and since the momentum distribution behaves in the tail as $dN/dp\propto(1-p)^{n-3}$, with $p$ the fraction of momentum of the visible system, these distributions will behave just as the single particle case. This explains why the derived exponent is the same in Eq.~\eqref{eq:unboostpt}, for a single visible massless particle, and in Eq.~\eqref{eq:etmultiple}, for the multiple visible system. This also allows us to conclude that the exponent for the $x_T$ distribution in the case of a transversely boosted parent is the same in the single and multiple visible particle systems, since the boost does not affect the previous arguments.

Table~\ref{tab:summary} summarizes all of these tail behaviours.  Note that if triggering does not depend on the specifics of the $X$ decays, for instance if one triggers on $X+\gamma, Z, $jet, then clearly one does not gain so substantially with a lowered threshold.  However, there are many cases in which observation of one, or a few, daughter particles is necessary for triggering, and so the general conclusion applies.

\begin{table}[h]
    \centering
    \begin{tabular}{cccc}
        \hline
     Parent Particle  &  Single Visible & Multiple Visible & Decay Chain \\
        \hline
    Stationary   & $\epsilon^{n-2}$ & $\epsilon^{2 n_I}$ & $\epsilon^{M-1}$ \\
     Boosted  & $\epsilon^{n-1}$ & $\epsilon^{2 n_I}$ & $\epsilon^{M}$ \\
     Transverse Projection  & $\epsilon_T^{n-3/2}$ & $\epsilon_T^{n-3/2}$ & $\epsilon^{M-1/2}$ \\
     Boosted Transverse Projection & $\epsilon_T^{n-1}$ & $\epsilon_T^{n-1}$ & $\epsilon^{M}$ \\
     \hline
    \end{tabular}
    \caption{Scaling of events above a kinematic threshold in the presence of $n$ effectively massless final state particles, of which $n_I$ are invisible.  For a decay chain $M$ is the number of steps in the chain.  The scalar $H_T$ result of Sec.~\ref{sec:HT} has not been included.}
    \label{tab:summary}
\end{table}

\section{Models}\label{sec:models}
The previous section demonstrated, through a class of simple examples, that experimental acceptance for certain classes of models are highly sensitive to trigger thresholds.  Here we extend this argument by exploring a variety of concrete specific model scenarios.

\subsubsection*{Dark Leakage}
The scenario we will sketch involves Abelian symmetries, however the extension to non-Abelian symmetries and irreps is possible and, perhaps, more plausible.  Consider a scenario in which a heavy parent particle $X$ is charged under two $\text{U}(1)$ symmetries $\text{U}(1)_X \times \text{U}(1)_S$.

\begin{figure}[t!]
\begin{center}
\includegraphics[width=0.5\textwidth]{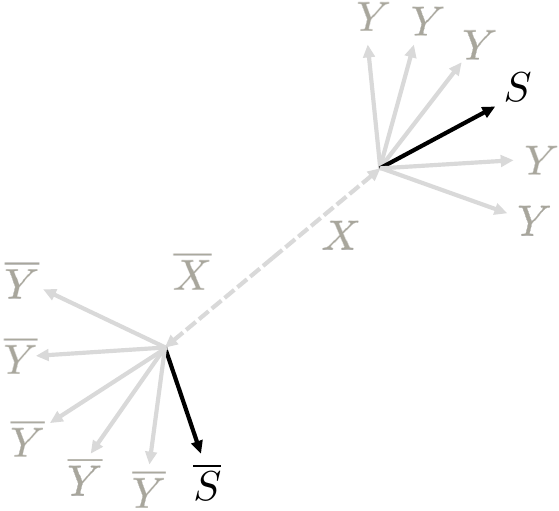} 
\caption{\label{fig:leak} An example of a dark leakage scenario in which considerable dark sector energy is produced at colliders with only a small amount leaking back into the visible sector.} 
\end{center}
\end{figure}

Suppose that no collider initial state has the same charge under this symmetry.  In this case the leading multiplicity of production at a collider would be pair production, such as $pp \to \overline{X} X$.  If $X$ carries $Q_X \gg 1$ charge under $\text{U}(1)_X$ and the lightest dark sector states $Y$ have unit charge then $X$ decays naturally give rise to a large-multiplicity final state.  This would be a form of dark shower, but not as a result of dark sector strong dynamics, rather as a result of dark symmetry.  Now suppose that the light dark sector states do not carry $\text{U}(1)_S$ charge but that some SM state $S$ does, with the same charge as $X$.  In this case the collider event would be
\begin{equation}
pp \to  \overline{X} X \to \overline{Y}^{Q_X} Y^{Q_X} \overline{S} S ~~,
\end{equation}
as depicted in Fig.~\ref{fig:leak}.  This decay could proceed via a cascade of intermediate particles or directly, through off-shell heavier states.

We call this scenario `Dark Leakage' since considerable dark sector energy is generated however only a small amount `leaks' back into the visible sector as long as $S$ does not occupy some privileged location in a decay sequence of intermediate states.  The SM states are then naturally soft as a result of the large multiplicity.  We would emphasise that the overall scenario described, in terms of the final state, may arise in a variety of underlying microphysical situations and the model as described should only be taken as a toy phenomenological example.\footnote{To some extent Dark Leakage resembles a large multiplicity generalisation of the framework presented in \cite{Alves:2013wra} in the context of Supersymmetry.  See also \cite{Agashe:2010gt}.}

Following the discussion of Sec.~\ref{sec:derivation}, if the distribution is dominated by the phase space, which is a reasonable assumption, the experimental acceptance will scale roughly as $\epsilon^{Q_X-1}$ for unboosted parents and as $\epsilon^{Q_X}$ for boosted parent particles, where again $\epsilon$ is the relative difference between the threshold cut energy and the maximum possible lab frame energy of $S$.  

As a concrete study of how trigger acceptances can be estimated analytically, let us consider triggering on $H_T$, the scalar sum of visible particles. Trigger-level analysis (TLA) and data scouting techniques have already shown the ability to lower triggers requirements in $H_T$ substantially~\cite{CMS:2024zhe,ATLAS:2024xna}. In this section we consider an illustrative reduction of $\sim1200$ GeV in standard triggers to $\sim580$ GeV with TLA or scouting, similar to the values on which full trigger efficiency was found.\footnote{In this work we do not distinguish between hardware or software based triggers, and take the trigger thresholds as idealized realizations to concretize our analytical results.} We will study a dark leakage scenario, where $X$ is pair produced through Drell-Yan (DY), with $M_X=1$ TeV and decays to one visible state and $n_I$ invisible particles. The decay exponent is the transversely boosted single visible entry of Tab.~\ref{tab:summary}, $N_{\epsilon_T}\propto\epsilon^{n_I}_T$. Given that $X$ is pair produced both decays are convoluted, resulting in
\begin{equation}
N^{\mathrm{pair}}_{\epsilon_T}\propto \epsilon_T^{2n_I
} ~~.\label{eq:leakageboost}
\end{equation}

In this scenario, it is important to take into consideration the fact that the pair of $X$ particles may be produced with significant transverse boost. We have already established that, while the tail exponent does not depend on the boost, the end-point of the distribution does. Indeed,
\begin{equation}
    H_T^{\mathrm{max}}= \sqrt{M^2_X+p^2_{T,X}} + p_{T,X}\,.
\end{equation}
As such the best way to estimate acceptance above some threshold $H_T^c$ in this scenario is to convolute the generated $p_T$ spectrum and the decay tail behaviour:
\begin{equation}
\label{eq:convolution}
    N(H_T>H^c_T)\propto  \int dp_T \frac{d\sigma}{dp_T} \epsilon_T^{2n_I} \Theta(H^{\mathrm{max}}_T-H^c_T)\,,
\end{equation}
where $\epsilon_T=(1-H^c_T/H^{\mathrm{max}}_T)$. One could take the production $p_T$ spectrum numerically and then test several different decay channels. However, it is also possible to have a semi-analytical estimation of the production spectrum of pair-produced scalars in DY.

For scalar pair production through a DY process one may write
\begin{equation}
\frac{d \hat{\sigma}}{d p_T } \propto \frac{p_T^3}{\hat{s}^3}\frac{1}{\sqrt{\beta^2-\frac{4p_T^2}{\hat{s}}}}\,,\qquad \beta=\sqrt{1-\frac{4M^2_X}{\hat{s}}}\,,
\end{equation}
where hatted quantities are defined at the partonic level. We convolute this quantity with the PDFs through
\begin{equation}
    \frac{d\sigma}{dp_T}\propto p_T^3 \int_{\tau_{\mathrm{min}}}^1 d\tau \frac{\mathcal{L}_{q\overline{q}}(\tau)}{\tau^3\sqrt{1-\tau_{\mathrm{min}}/\tau}}\,,
\end{equation}
where $\tau=\hat{s}/s$, $\tau_{\mathrm{min}}=4(M_X^2+p_T^2)/s$ and $\mathcal{L}_{q\overline{q}}$ is the quark-antiquark luminosity function. We consider the parameterization $\mathcal{L}_{q\overline{q}}\,\propto\,\tau^{-a}(1-\tau)^b$~\cite{Arkani-Hamed:2007gys,Leike:1998wr,Sterman:2013nya}. The resulting distribution is given by
\begin{equation}
    \frac{d\sigma}{dp_T}\propto p_T^3(1-\tau_{\rm min})^{b+\frac12}\
{}_2F_1\left(
a+\frac52,b+1;b+\frac32;
1-\tau_{\rm min}\right).
\end{equation}
We fit the parameters $a$ and $b$ using a PDF from the NNPDF2.3 set~\cite{Ball:2012cx,Buckley:2014ana}. Different quark species were weighted according to their charges. The fit was done at a factorization scale of 1 TeV and over the range $2\,\mathrm{TeV}\leq\sqrt{\hat{s}}\leq6\,\mathrm{TeV}$. The resulting values were $a\approx2.20$ and $b \approx 19.23$. 

\begin{figure}[t!]
	\centering
\includegraphics[width=0.49\linewidth]{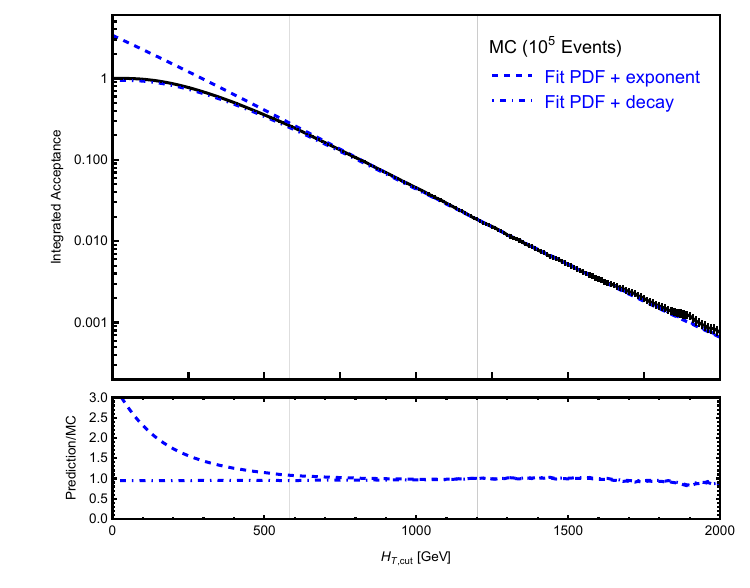}
\includegraphics[width=0.49\linewidth]{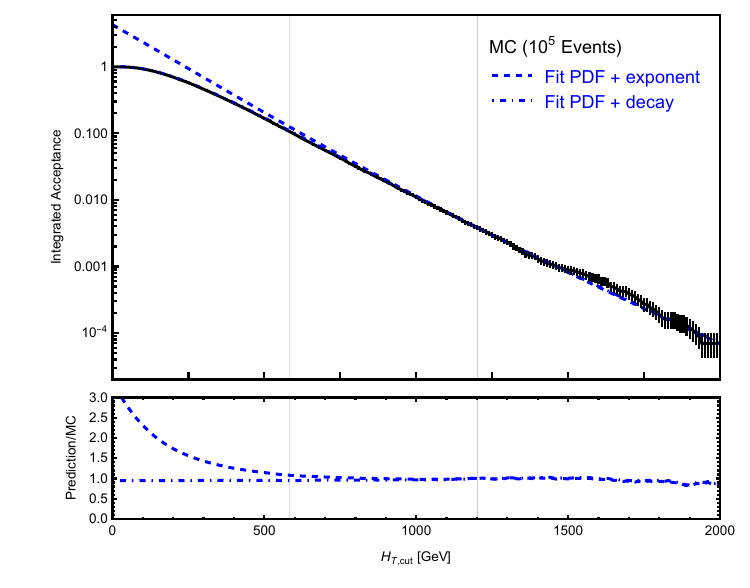}
	\caption{Integrated acceptance as a function of the $H_T$ threshold for a parent particle mass of $M_X = 1$ TeV with $Q_X=n_I=4$ (left) and $Q_X=n_I=6$ (right).  Monte Carlo is compared to the analytic expressions employing the tail-exponent approximation (Eq.~\eqref{eq:leakageboost}, dashed) and the full decay distribution (Eq.~\eqref{eq:fullpt}, dot-dashed), with the analytic PDF fit anchored at 1.2 TeV.  Illustrative $H_T$ cuts are shown as vertical gray lines.}
	\label{fig:subfigures3}
\end{figure}

With this we can now analytically predict the $H_T$ distribution. In Fig.~\ref{fig:subfigures3}, we show the comparison with the MadGraph generation assuming $X$ decays to 1 visible and 4 or 6 invisible states respectively. We show the predicted result considering only the tail-exponent approximation in dashed line and using the full decay distribution, Eq.~\eqref{eq:fullpt}. The considered $H_T$ thresholds, 580 and 1200 GeV, are represented by the vertical lines. The tail-exponent approximation works well in this region.

For $n_I=4$ and $n_I=6$, the putative improvement in $H_T$ thresholds results in a signal acceptance improvement of a factor of 14.3 and 28.0 respectively (from our MC simulations). The fitted PDF and tail-exponent analytical convolution predicts factors of 15.4 and 33.  This represents a 8\% and 18\% overestimation respectively, which is acceptable for an approximation of this nature. Considering the full distribution gives even more reliable predictions which deviate only by 5\% and 2\% for this example, at the cost of a more involved estimation procedure. 

\subsubsection*{Dark Showers}
Another well-motivated class of scenarios concerns `Dark Showers', involving  the production of dark sector partons charged under a QCD-like theory which subsequently hadronise into a dark shower, as could arise in the context of general hidden valleys \cite{Strassler:2006im,Han:2007ae}.  Some of the resulting dark hadrons can then decay into visible sector final states, giving rise to a rich collider phenomenology.  There are many studies of such scenarios and so we refer the reader to \cite{Albouy:2022cin,Knapen:2021eip,Cohen:2020afv} for comprehensive reviews, to \cite{Strassler:2006ri,Strassler:2008fv} for additional early theoretical motivations and \cite{Cohen:2015toa,Cohen:2017pzm,Beauchesne:2017yhh,Beauchesne:2018myj,Kar:2020bws,CMS:2021dzg,Schwaller:2015gea,Pierce:2017taw,CMS:2018bvr,Born:2023vll,CMS:2024gxp,Cheng:2024hvq} for more phenomenological aspects, including semi-visible, displaced and emerging jets.

The final state distributions for dark showers depend on the details of hadronisation in the dark sector.  In practical terms the modelling of hadronisation in Pythia, used here, is driven by the nature of the Lund fragmentation function (see e.g.\ \cite{Andersson:1997xwk}).   Denoting $x$ as the fraction of available momentum carried by a hadron upon string fragmentation, normalised such that the maximum value is at unity, then in the regime where $x$ is large this fragmentation function behaves as
\begin{equation}\label{eq:Lund}
f(x) \sim \frac{1}{x} (1-x)^a ~~. 
\end{equation}
The prefactor follows from the flat rapidity distribution at smaller $x$ values and the confining scale determines $a$, which is ultimately phenomenologically determined but is related to the dark hadron multiplicity in the shower and acts to suppress individual hadrons from carrying away a large share of the total available energy.

We note that the $(1-x)^a$ factor is strongly reminiscent of the phase space factor found earlier for high multiplicity final states.  Indeed, this is no accident as this scaling arises generally when a quantity is partitioned amongst a number of constituents.  In some cases this is referred to as the `spectator relation' wherein the constituents are the spectators.  This connection is made more explicit in \cite{Andersson:1997xwk}.

For dark sector hadronisation the number of final state particles is not fixed, as in the examples of Sec.~\ref{sec:derivation}.  As a result, one can think of $a$ as being related to the `typical' number of final state hadrons.  Nonetheless, in Eq.~\eqref{eq:Lund} we see that as $x\to 1$ the distribution effectively scales as $(1-x)^a$ and so we expect that if a detector threshold lies near the end of this distribution a similar scaling to the examples of Sec.~\ref{sec:derivation} would arise.

\begin{figure}[t!]
\begin{center}
\includegraphics[width=0.60\textwidth]{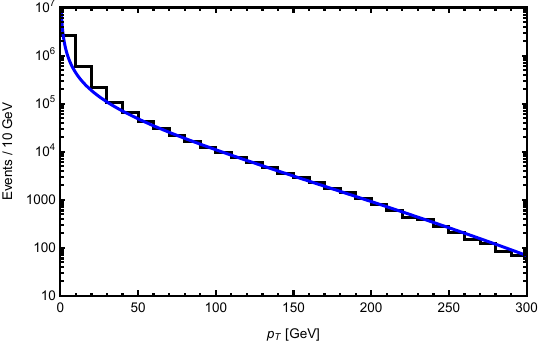} 
\caption{\label{fig:dshow} Fit of Eq.~\eqref{eq:darkfit} to the dark meson $p_T$ spectrum for the benchmark described in the text.} 
\end{center}
\end{figure}

Indeed, in Fig.~\ref{fig:dshow} we show the $p_T$ distribution of the dark mesons which emerge in an event where the shower originates after the production of dark quarks in $Z'$ decay.  The full event is thus $pp \to Z' \to \overline{q}_D q_D \to $ dark hadrons.  In this example $M_{Z'} = 200$ GeV, $M_{q_D} = 0.5$ GeV, $M_{\pi_D} = 1$ GeV and the dark gauge group is SU$(5)$, with events generated using the PYTHIA hidden valley module \cite{Carloni:2010tw,Carloni:2011kk,Bierlich:2022pfr}.

For this example the $p_T$ distribution is empirically fit well by a function of the form
\begin{equation}\label{eq:darkfit}
\frac{dN}{dx_T} \sim \frac{1}{x_T} (1-x_T)^a ~~,
\end{equation}
where in this example $a \approx 10$ and $x_T=p_T/p_T^0$ has been normalised in units of $p_T^{0}\approx 700$ GeV in this instance.  The latter has been determined only by fitting to the distribution, however it should be noted that this value is ultimately determined by the largest ISR boosts of the $Z'$ and so depends on the PDFs and production mechanism for a parent particle.  The value for $a$ is significantly lower than the mean number of dark mesons produced per hard dark quark, which was $\overline{N}_{\pi_D} \approx 19$.  This can be understood as the events which produce the highest $p_T$ dark mesons in the tail will also be those in which fewer final state dark hadrons are produced.  Fig.~\ref{fig:dshow} contains events with a large ISR boost.  A fixed boost will only change the exponent $a$ by an $\mathcal{O}(1)$ value, as for the other cases shown in Tab.~\ref{tab:summary}.  Here the boost is not fixed, but averaged over ISR recoil and varying shower multiplicities, thus $a$ is best thought of as an effective exponent rather than derived quantity.

Ultimately, we see that even for dark showers one finds tails of kinematic distributions which exhibit the polynomial scaling discussed throughout Sec.~\ref{sec:derivation}, in this example as $N_{\epsilon_T} \propto \epsilon_T^{n-q}$, where $n$ is the typical final state multiplicity and $q$ is a number which depends on production dynamics and showering spectra.  Nevertheless, if triggering depends on the visible decay of some minority of dark hadrons, or perhaps even a single one if visible decays are rare, then a polynomial improvement in acceptance with large exponent can again be found for modest reductions in trigger thresholds.

\subsubsection*{Soft Unclustered Energy Patterns}
SUEPs, or `Soft Bombs' were proposed as a related potential collider signature of strongly coupled hidden sectors which exhibit parton-showering phenomena \cite{Knapen:2016hky,Strassler:2008bv,Barron:2021btf} with rich collider phenomenology both on the theory \cite{Carloni:2010tw,Carloni:2011kk,Cesarotti:2020uod,Cesarotti:2020hwb,Knapen:2021eip} and experimental \cite{CMS:2024nca,CMS:2026jia,ATLAS:2026fso,CMS:2026vok} fronts.  What discriminates SUEPs from standard dark showers is the showering phenomena.  For dark showers, as for QCD, one assumes the gauge coupling is perturbative from the hard scale down to the hadronisation scale, giving rise to an underlying perturbative showering dynamics.  For SUEPs one has a large 't Hooft coupling all the way between the hard scale and the hadronisation scale and so a perturbative 4D description is absent.

For SUEPs the daughter particle phase space distribution of post-hadronisation dark sector hadrons (here collectively denoted $\phi$) is commonly approximated by a Maxwell-Boltzmann distribution \cite{Knapen:2021eip}
\begin{equation}
\label{eq:maxwell}
\frac{dN}{d^3 \bold{p}} \propto e^{-\frac{\sqrt{\bold{p}^2+m_\phi^2}}{T}} ~~,
\end{equation}
where $T$ is a parameter related to the confinement scale and one expects $T\sim M_\phi$.  Note that the momentum distribution does not depend on the parent particle mass $M_X$.  Rather $M_X$ controls the total energy deposited and the average particle multiplicity depends on the ratio $M_X/M_\phi$.

\begin{figure}[t!]
\begin{center}
\includegraphics[width=0.45\textwidth]{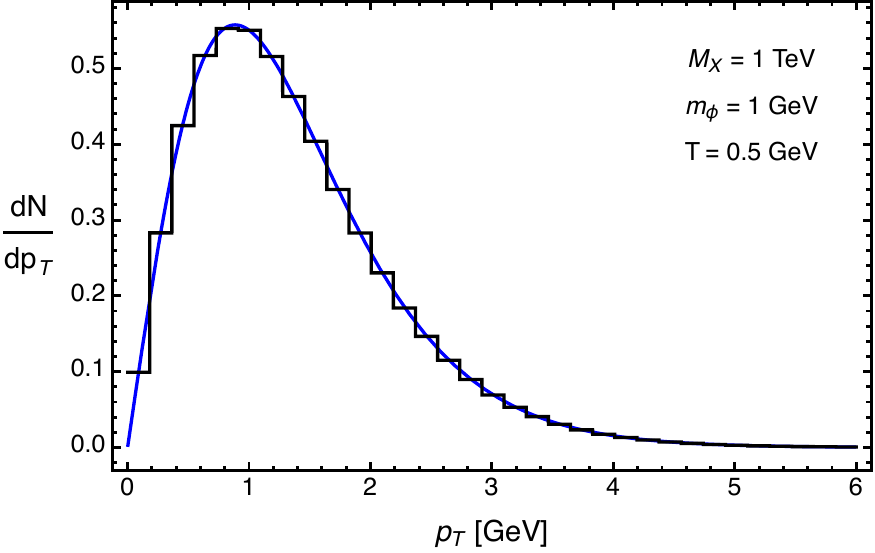} ~ \includegraphics[width=0.45\textwidth]{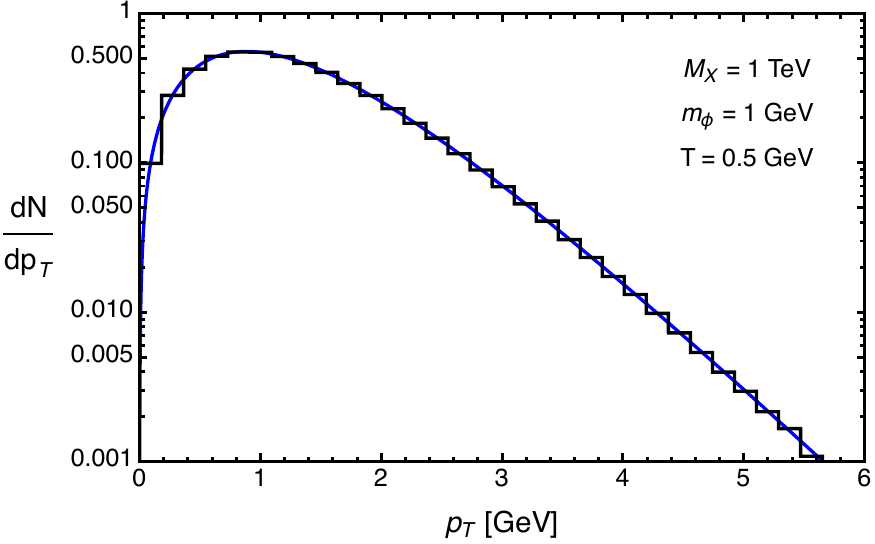} 
\caption{\label{fig:SUEP} Example SUEP $p_T$ spectra for $M_\Phi = 1$ TeV, $M_\phi = 1$ GeV and $T = 0.5$ GeV.  The blue line is the $p_T$ distribution Eq.~\ref{eq:SUEPpT} and the black lines show the histogram distribution generated with the PYTHIA Hidden Valley module \cite{Carloni:2010tw,Carloni:2011kk,Knapen:2021eip}.} 
\end{center}
\end{figure}

The normalised $p_T$ distribution in the parent particle rest frame is thus
\begin{equation}
\frac{dN}{d p_T} = \frac{p_T \sqrt{p_T^2 + m_\phi^2}}{m_\phi^2 T K_2 \left(\frac{m_\phi}{T}\right)} K_1 \left(\frac{\sqrt{p_T^2 + m_\phi^2}}{T} \right) ~~.
\label{eq:SUEPpT}
\end{equation}
where $K_i$ is the modified Bessel function of the $i^{\text{th}}$ kind.\footnote{This distribution was also derived in the context of heavy ion collisions in \cite{Schnedermann:1993ws}.}  This distribution is plotted in Fig.~\ref{fig:SUEP} where the analytic expression is shown to provide an excellent fit to the data generated using the PYTHIA Hidden Valley module \cite{Carloni:2010tw,Carloni:2011kk,Knapen:2021eip}.

The resulting number of daughter particles above some threshold $p_{T_c}$ is
\begin{equation}
N_c = \frac{p_{T_c}^2 + m_\phi^2}{m_\phi^2 K_2 \left(\frac{m_\phi}{T}\right)} K_2 \left(\frac{\sqrt{p_{T_c}^2 + m_\phi^2}}{T} \right) ~~,
\end{equation}
which scales, in the large $p_{T_c}$ limit as
\begin{equation}
N_c ~ \propto ~ p_{T_c}^{3/2} e^{-\frac{p_{T_c}}{T}}  ~~.\label{eq:SUEPN}
\end{equation}
As a result, for an improvement in $p_{T}$ cut $\Delta p_{T_c} \gtrsim T$ the acceptance is improved exponentially in instances where the magnitude of change in cut is greater than the SUEP confinement scale $\sim T$.\footnote{See also \cite{DiPetrillo:2022qsb} which considers triggering sensitivity to $p_T$ cuts in simulated events.}

Now consider the case in which the SUEP gives rise to dark mesons, $\phi$, according to \eqref{eq:maxwell}, which then decay into visible SM particles. This is the case of the decay chain introduced in section~\ref{sec:derivation}, where the meson will correspond to the boosted parent case, with an energy given by the thermal distribution. The final state SM particles will have energy fraction $x=p/E_\phi$, following Eq.~\eqref{eq:decaychainMboosted}. Averaging over meson energies, the distribution of daughter particles is therefore
\begin{equation}
\frac{dN_d}{dp}\propto\int dE_\phi\,\frac{dN_\phi}{dE_\phi}\;\frac{1}{E_\phi}\,
\frac{dN_M}{dx}\bigg|_{x=p/E_\phi}\,,
\label{eq:suep_fold}
\end{equation}
where $M$ corresponds to an $M$-step decay chain and $dN/dE_\phi = 4\pi p_\phi E_\phi dN/d^3p$. For a single step decay $M=1$, the integral can be solved to give 
\begin{equation}
\label{eq:dnddp}
\frac{dN_d}{dp} ~\propto~ \frac{E_{\mathrm{min}}+T }{m_\phi^2 K_2 \left(\frac{m_\phi}{T}\right)}e^{-\frac{E_{\mathrm{min}}}{T}}\, ~~~~,~~~~ E_{\mathrm{min}} =p + \frac{m^2_\phi}{4p}
\end{equation}
where $E_{\mathrm{min}}$ is the minimum energy $\phi$ needs to produce a daughter with momenta $p$. In the transverse plane
\begin{equation}
\label{eq:SUEPtransverse}
    \frac{dN_d}{dp_T} = \int dp \frac{dN_d}{dp} \frac{p_T}{p\sqrt{p^2-p^2_T}}
\end{equation}
In the large $p_T\gg T$ limit,
\begin{equation}
\label{eq:SUEPtailunboosted}
    N^d_c\propto p^{1/2}_{T_c} e^{-\frac{p_{T_c}}{T}} ~~.
\end{equation}

The strategy of \cite{ATLAS:2026fso} is to trigger in the $p_T$ of final state muons.\footnote{Which is also the case for the study ~\cite{DiPetrillo:2022qsb}.} In these studies the dark meson $\phi$ decays firstly to two dark photons  and only then each of them to two muons. This corresponds to a decay chain with $M=2$. This can be accommodated in \eqref{eq:suep_fold} by considering the $dN_2/dx$:
\begin{equation}
    \frac{dN_d}{dp} \propto p^{2-M} e^{-p/T}  ~~,
\end{equation}
which results in $N^\mu_c ~\propto ~ p^{-1/2}_{T_{c}}e^{-\frac{p_{T_c}}{T}}$ for $M=2$ after the projection to the transverse plane following Eq.~\eqref{eq:SUEPtransverse} and $N^\mu_c\propto p^{3/2-M}_{T_{c}}e^{-\frac{p_{T_c}}{T}}$, for an arbitrary number of steps.

To compare with the observations by the collaborations, there is one missing ingredient which is the transverse boost, due to ISR (in the case of a SUEP produced by gluon fusion). With primed quantities in the lab frame, we can write the meson momentum distribution as $dN/d^3p' \propto E/E' \, e^{-E/T}$, where $E = \gamma(E'-\beta. \overrightarrow{p}')$. Projecting onto the transverse plane, looking at the tail behaviour results in
\begin{equation}
\label{eq:SUEPtailboosted}
    \frac{dN_\phi}{dp_T'} \propto p_T' e^{-\frac{p_T'}{T D}} \,\qquad D\equiv \frac{m_{T,S}+p_{T,S}}{m_S}\,.
\end{equation}
Note that the distribution for final state particles will be $\propto p_T'^{1-M} e^{-\frac{p_T'}{T D}}$.

\begin{figure}[t!]
\begin{center}
\includegraphics[width=\textwidth]{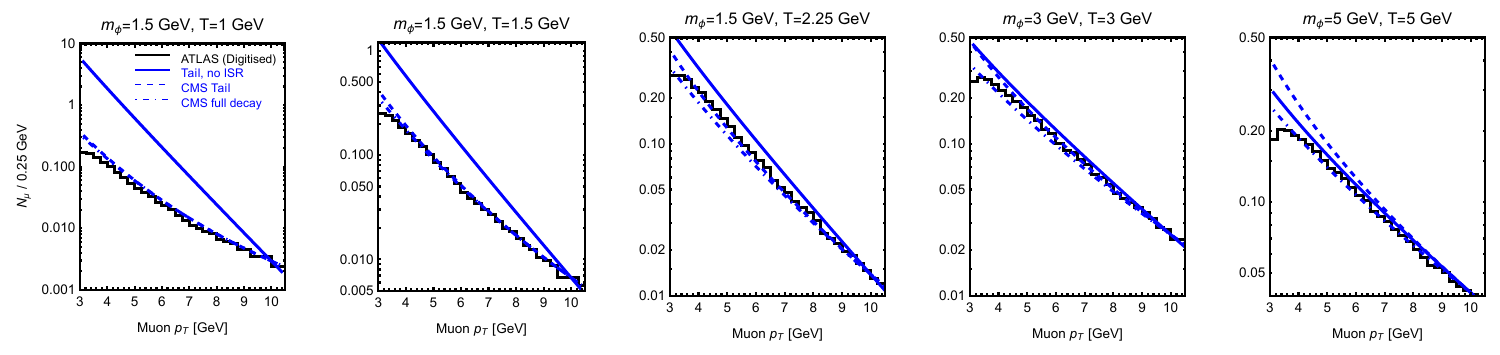}
\caption{\label{fig:atlasvspowerlaw} Comparison of the distribution of final state muons digitized from Ref.~\cite{ATLAS:2026fso} and the power-law behaviour derived in the text, $dN^\mu_c/dp_T ~\propto ~ p^{-1/2}_{T_{c}}e^{-\frac{p_{T_c}}{T}}$ (tail, no ISR) normalized at $p_T=10$ GeV. Dashed line is this decay exponent convoluted with the $p_T$ spectrum of a Higgs boson produced from gluon fusion and the dashed dotted line corresponds to this convolution with the full decay function of Eq.~\eqref{eq:suep_fold} (for M=2) numerically evaluated. The benchmark point is $m_X=125$ GeV and $M_A'=0.5$ GeV.} 
\end{center}
\end{figure}

The ratio of the unboosted and boosted results is proportional to $p_T^{1/2}e^{-\frac{p_T'}{T}\left(1-\frac{1}{D}\right)}$. For a given $p_T$ the effect of neglecting ISR is therefore more significant for 
smaller $T$. This can be seen in Fig.~\ref{fig:atlasvspowerlaw}, where we compare the distributions given by the full simulation pipeline employed by the ATLAS collaboration and the behaviour of $N^\mu_c ~\propto ~ p^{-1/2}_{T_{c}}e^{-\frac{p_{T_c}}{T}}$, normalized to give the same yield at $p_T=10$ GeV. For lower values of $T$, the ISR effect is relevant and a more faithful description can be achieved by convoluting Eq.~\eqref{eq:SUEPtailboosted} with the ISR spectrum for scalar with $m_X=125$ GeV produced by gluon fusion, in the same vein as was done in Eq.~\eqref{eq:convolution}. For this exercise, we take the simulated $p_T$ spectrum of the Higgs in gluon fusion from Fig. 2b of Ref.~\cite{CMS:2018gwt}. The results of this convolution are shown in the dashed line in Fig.~\ref{fig:atlasvspowerlaw}, providing agreement across the temperatures considered. We have split the analysis into production, through a once-simulated $p_T$ spectrum, and the decay part which, being simply an analytical exponent, allows one to test different SUEP parameters and decay options with no need for repeated simulation of these alternatives. Fig.~\ref{fig:atlasvspowerlaw} also shows a line considering the full decay function, and not the asymptotic tail exponent derived here, to show that an even better agreement can be obtained at the expense of a less simplified prediction.

To make our discussion concrete we can estimate, with the analytical results we derived so far, how much better the trigger with 2015-2016 data (3 muons with $p_T > 6$ GeV) did versus the 2017-2018 data (4 muons with $p_T> 4$ GeV), both used in~\cite{ATLAS:2026fso}. For $\phi\to A'A'\to4\mu$ (two step-decay, assuming $m_\phi\gg m_{A'}$), the muon spectrum (SUEP rest frame) is
\begin{equation}
\frac{dN_\mu}{dp_T}\simeq A\,p_T^{-1/2}e^{-p_T/T},\qquad
A=\frac{4Br(A'\to\mu^+\mu^-)T}{m_\phi^2K_2(m_\phi/T)}\sqrt{\frac{\pi T}{2}},
\end{equation}
per meson, where $Br(A'\to\mu^+\mu^-)$ is the branching ratio of the dark photon to muons. The mean number of muons above a certain threshold is therefore
\begin{equation}
\bar n(p_{T_c})= N_\phi\int_{p_{T,c}}^\infty\frac{dN_\mu}{dp_T} dp_T
\;\simeq\;N_\phi A\,T\,p_{T_c}^{-1/2}e^{-p_{T_c}/T}\,,
\end{equation}
where $N_\phi$ is the number of mesons arising from the SUEP decay and $N_\mu$ is the number of muons per meson. Assuming a Poisson sampling, $P(n\ge k\mid\bar n)=1-\sum_{j=0}^{k-1}e^{-\bar n}\bar n^{\,j}/j!$ the ratio between the two selections results in
a yield improvement for the 4 muon selection of 79\% for $m_X=125$~GeV, $m_\phi=2$~GeV and $T=4$~GeV. The point of this example is that, particularly in regimes where the boost is not important, the analytical results derived here are enough for an estimate of the improvement expected in multi-object triggers.

On a similar note, we can also recover some of the results presented in Ref.~\cite{DiPetrillo:2022qsb}. There, $\phi$ is assumed to decay to $d\overline{d}$. At $1$~GeV the $d\bar d$ system hadronizes into two or three pions, which should behave somewhere between one and two decay steps. In Fig. 3b of Ref.~\cite{DiPetrillo:2022qsb} the authors show the distribution of events with number of tracks above different thresholds. Conservatively assuming a one-step decay we obtain, for $m_S=800$~GeV and $m_\phi=T=1$~GeV, an improvement on the yield of approximately $\sim2.2$, compared with the $\sim2.6$ improvement inferred from Fig. 3b of Ref.~\cite{DiPetrillo:2022qsb} when decreasing the $p_T$ threshold from $2$~GeV to $1$~GeV. 

\section{Conclusions}\label{sec:conc}
If technological developments allow trigger thresholds for exotic new BSM phenomena at the LHC to be lowered by $\mathcal{O}(1)$ factors relative to pre-existing thresholds what do we stand to gain?  In this work we have attempted to quantify the answer to this question in the context of signatures exhibiting large-multiplicity soft final states, of which some subset are observable, without recourse to detailed simulations.  In other words, to provide a `back-of-the-envelope' answer.

In many cases our analytic results are accurate and universal, in the sense that they apply to a wide variety of different underlying BSM scenarios.  Of greatest significance is the summary of Tab.\ \ref{tab:summary} which shows that in democratic isotropic decays of heavy new BSM states to a large multiplicity of final states, visible or hidden, the rate of triggered events scales as $\epsilon^{p-k}$, where $k$ is $\mathcal{O}(1)$ and $p$ is proportional to the final state multiplicity.  The practical consequence is that marginal trigger threshold gains can result in substantial increases in acceptance for BSM physics.

There are certain model-dependent aspects that cannot be addressed in generality in this work.  For instance, if triggering also involves additional collider variables, such as an additional ISR jet or photon + MET.  In this case one may be able to investigate an event after the initial trigger to examine for additional soft objects not used in triggering.  Or, it may be that not observing the soft objects may be sufficient to place significant constraints on a model from e.g.\ monojet searches.  Such aspects can only be investigated on a model-by-model basis and are highly sensitive to additional aspects of detector performance.

The consequences for discovery potential from a trigger improvement would also necessarily require a study of the relevant backgrounds falling into the larger acceptance region. At this level, our claims concern only the improved signal coverage: From the trigger point of view we are maximizing the number of signal events that can be stored. Our conclusions therefore represent a limiting case where an analysis manages to disentangle fully the signal from background. It is not clear whether this limit is ever to be reached, but improvements on data analysis techniques, potentially driven by artificial intelligence, may bring us closer.

Besides studying the analytical decay behaviour of a heavy particle resulting in a soft high-multiplicity final state, we also explored how production at hadron colliders can affect the final distributions. We divided the complete computation into a convolution from a production distribution, such as a $p_T$ spectrum of the initial heavy particle, with the derived decay behaviour. This way, even if the production step necessitates some MC input, it must only be done once and the decay, which involves  more moving parts, from the number of visible and invisible states to the number of decay steps to other model-building parameters (in dark showers or SUEPs), can be addressed analytically, facilitating a much broader phenomenological study. 

It is widely appreciated that exotic BSM signatures with low SM backgrounds are an area of particular promise in the HL-LHC era.  This shifts the focus somewhat from background mitigation in classic searches towards acceptance optimisation for exotica.  In this work we have developed an analytic portrait of how trigger thresholds impact one motivated area of that exotic landscape.  

\acknowledgments
We thank Michelangelo Mangano for useful discussions and the Next Generation Triggers project at CERN for support and the motivation to look into these questions. This work is partially funded by the Eric \& Wendy Schmidt Fund for Strategic Innovation through the CERN Next Generation Triggers project under Grant Agreement No. SIF-2023-004. ChatGPT was used to find analytic solutions to some integrals and for verification of final versions of the preprint draft in the form of a putative referee.

\bibliographystyle{JHEP}
\bibliography{refs}

\providecommand{\href}[2]{#2}\begingroup\raggedright\begin{thebibliography}{10}

\bibitem{Giudice:2011ib}
G.F.~Giudice, B.~Gripaios and R.~Mahbubani, \emph{{Counting dark matter
  particles in LHC events}},
  \href{https://doi.org/10.1103/PhysRevD.85.075019}{\emph{Phys. Rev. D}
  {\bfseries 85} (2012) 075019}
  [\href{https://arxiv.org/abs/1108.1800}{{\ttfamily 1108.1800}}].

\bibitem{Agashe:2012fs}
K.~Agashe, R.~Franceschini, D.~Kim and K.~Wardlow, \emph{{Using Energy Peaks to
  Count Dark Matter Particles in Decays}},
  \href{https://doi.org/10.1016/j.dark.2013.03.003}{\emph{Phys. Dark Univ.}
  {\bfseries 2} (2013) 72} [\href{https://arxiv.org/abs/1212.5230}{{\ttfamily
  1212.5230}}].

\bibitem{Alwall:2014hca}
J.~Alwall, R.~Frederix, S.~Frixione, V.~Hirschi, F.~Maltoni, O.~Mattelaer
  et~al., \emph{{The automated computation of tree-level and next-to-leading
  order differential cross sections, and their matching to parton shower
  simulations}}, \href{https://doi.org/10.1007/JHEP07(2014)079}{\emph{JHEP}
  {\bfseries 07} (2014) 079} [\href{https://arxiv.org/abs/1405.0301}{{\ttfamily
  1405.0301}}].

\bibitem{DAgnolo:2019cio}
R.T.~D'Agnolo and M.~Low, \emph{{Disorder and mimesis at hadron colliders}},
  \href{https://doi.org/10.1007/JHEP08(2019)163}{\emph{JHEP} {\bfseries 08}
  (2019) 163} [\href{https://arxiv.org/abs/1902.05535}{{\ttfamily
  1902.05535}}].

\bibitem{DAgnolo:2025cxb}
R.T.~D'Agnolo, M.~Ettengruber and L.-T.~Wang, \emph{{Landscapes at colliders}},
  \href{https://doi.org/10.1007/JHEP09(2026)256}{\emph{JHEP} {\bfseries 09}
  (2026) 256} [\href{https://arxiv.org/abs/2512.18001}{{\ttfamily
  2512.18001}}].

\bibitem{Mardon:2009rc}
J.~Mardon, Y.~Nomura, D.~Stolarski and J.~Thaler, \emph{{Dark Matter Signals
  from Cascade Annihilations}},
  \href{https://doi.org/10.1088/1475-7516/2009/05/016}{\emph{JCAP} {\bfseries
  05} (2009) 016} [\href{https://arxiv.org/abs/0901.2926}{{\ttfamily
  0901.2926}}].

\bibitem{Alves:2013wra}
D.S.M.~Alves, J.~Liu and N.~Weiner, \emph{{Hiding Missing Energy in Missing
  Energy}}, \href{https://doi.org/10.1007/JHEP04(2015)088}{\emph{JHEP}
  {\bfseries 04} (2015) 088} [\href{https://arxiv.org/abs/1312.4965}{{\ttfamily
  1312.4965}}].

\bibitem{Agashe:2010gt}
K.~Agashe, D.~Kim, M.~Toharia and D.G.E.~Walker, \emph{{Distinguishing Dark
  Matter Stabilization Symmetries Using Multiple Kinematic Edges and Cusps}},
  \href{https://doi.org/10.1103/PhysRevD.82.015007}{\emph{Phys. Rev. D}
  {\bfseries 82} (2010) 015007}
  [\href{https://arxiv.org/abs/1003.0899}{{\ttfamily 1003.0899}}].

\bibitem{CMS:2024zhe}
{\scshape CMS} collaboration, \emph{{Enriching the physics program of the CMS
  experiment via data scouting and data parking}},
  \href{https://doi.org/10.1016/j.physrep.2024.09.006}{\emph{Phys. Rept.}
  {\bfseries 1115} (2025) 678}
  [\href{https://arxiv.org/abs/2403.16134}{{\ttfamily 2403.16134}}].

\bibitem{ATLAS:2024xna}
{\scshape ATLAS} collaboration, \emph{{The ATLAS trigger system for LHC Run 3
  and trigger performance in 2022}},
  \href{https://doi.org/10.1088/1748-0221/19/06/P06029}{\emph{JINST} {\bfseries
  19} (2024) P06029} [\href{https://arxiv.org/abs/2401.06630}{{\ttfamily
  2401.06630}}].

\bibitem{Arkani-Hamed:2007gys}
N.~Arkani-Hamed, P.~Schuster, N.~Toro, J.~Thaler, L.-T.~Wang, B.~Knuteson
  et~al., \emph{{MARMOSET: The Path from LHC Data to the New Standard Model via
  On-Shell Effective Theories}},
  \href{https://arxiv.org/abs/hep-ph/0703088}{{\ttfamily hep-ph/0703088}}.

\bibitem{Leike:1998wr}
A.~Leike, \emph{{The Phenomenology of extra neutral gauge bosons}},
  \href{https://doi.org/10.1016/S0370-1573(98)00133-1}{\emph{Phys. Rept.}
  {\bfseries 317} (1999) 143}
  [\href{https://arxiv.org/abs/hep-ph/9805494}{{\ttfamily hep-ph/9805494}}].

\bibitem{Sterman:2013nya}
G.~Sterman and M.~Zeng, \emph{{Quantifying Comparisons of Threshold
  Resummations}}, \href{https://doi.org/10.1007/JHEP05(2014)132}{\emph{JHEP}
  {\bfseries 05} (2014) 132} [\href{https://arxiv.org/abs/1312.5397}{{\ttfamily
  1312.5397}}].

\bibitem{Ball:2012cx}
R.D.~Ball et~al., \emph{{Parton distributions with LHC data}},
  \href{https://doi.org/10.1016/j.nuclphysb.2012.10.003}{\emph{Nucl. Phys. B}
  {\bfseries 867} (2013) 244}
  [\href{https://arxiv.org/abs/1207.1303}{{\ttfamily 1207.1303}}].

\bibitem{Buckley:2014ana}
A.~Buckley, J.~Ferrando, S.~Lloyd, K.~Nordstr{\"o}m, B.~Page, M.~R{\"u}fenacht
  et~al., \emph{{LHAPDF6: parton density access in the LHC precision era}},
  \href{https://doi.org/10.1140/epjc/s10052-015-3318-8}{\emph{Eur. Phys. J. C}
  {\bfseries 75} (2015) 132} [\href{https://arxiv.org/abs/1412.7420}{{\ttfamily
  1412.7420}}].

\bibitem{Strassler:2006im}
M.J.~Strassler and K.M.~Zurek, \emph{{Echoes of a hidden valley at hadron
  colliders}},
  \href{https://doi.org/10.1016/j.physletb.2007.06.055}{\emph{Phys. Lett. B}
  {\bfseries 651} (2007) 374}
  [\href{https://arxiv.org/abs/hep-ph/0604261}{{\ttfamily hep-ph/0604261}}].

\bibitem{Han:2007ae}
T.~Han, Z.~Si, K.M.~Zurek and M.J.~Strassler, \emph{{Phenomenology of hidden
  valleys at hadron colliders}},
  \href{https://doi.org/10.1088/1126-6708/2008/07/008}{\emph{JHEP} {\bfseries
  07} (2008) 008} [\href{https://arxiv.org/abs/0712.2041}{{\ttfamily
  0712.2041}}].

\bibitem{Albouy:2022cin}
G.~Albouy et~al., \emph{{Theory, phenomenology, and experimental avenues for
  dark showers: a Snowmass 2021 report}},
  \href{https://doi.org/10.1140/epjc/s10052-022-11048-8}{\emph{Eur. Phys. J. C}
  {\bfseries 82} (2022) 1132}
  [\href{https://arxiv.org/abs/2203.09503}{{\ttfamily 2203.09503}}].

\bibitem{Knapen:2021eip}
S.~Knapen, J.~Shelton and D.~Xu, \emph{{Perturbative benchmark models for a
  dark shower search program}},
  \href{https://doi.org/10.1103/PhysRevD.103.115013}{\emph{Phys. Rev. D}
  {\bfseries 103} (2021) 115013}
  [\href{https://arxiv.org/abs/2103.01238}{{\ttfamily 2103.01238}}].

\bibitem{Cohen:2020afv}
T.~Cohen, J.~Doss and M.~Freytsis, \emph{{Jet Substructure from Dark Sector
  Showers}}, \href{https://doi.org/10.1007/JHEP09(2020)118}{\emph{JHEP}
  {\bfseries 09} (2020) 118}
  [\href{https://arxiv.org/abs/2004.00631}{{\ttfamily 2004.00631}}].

\bibitem{Strassler:2006ri}
M.J.~Strassler and K.M.~Zurek, \emph{{Discovering the Higgs through
  highly-displaced vertices}},
  \href{https://doi.org/10.1016/j.physletb.2008.02.008}{\emph{Phys. Lett. B}
  {\bfseries 661} (2008) 263}
  [\href{https://arxiv.org/abs/hep-ph/0605193}{{\ttfamily hep-ph/0605193}}].

\bibitem{Strassler:2008fv}
M.J.~Strassler, \emph{{On the Phenomenology of Hidden Valleys with Heavy
  Flavor}},  \href{https://arxiv.org/abs/0806.2385}{{\ttfamily 0806.2385}}.

\bibitem{Cohen:2015toa}
T.~Cohen, M.~Lisanti and H.K.~Lou, \emph{{Semivisible Jets: Dark Matter
  Undercover at the LHC}},
  \href{https://doi.org/10.1103/PhysRevLett.115.171804}{\emph{Phys. Rev. Lett.}
  {\bfseries 115} (2015) 171804}
  [\href{https://arxiv.org/abs/1503.00009}{{\ttfamily 1503.00009}}].

\bibitem{Cohen:2017pzm}
T.~Cohen, M.~Lisanti, H.K.~Lou and S.~Mishra-Sharma, \emph{{LHC Searches for
  Dark Sector Showers}},
  \href{https://doi.org/10.1007/JHEP11(2017)196}{\emph{JHEP} {\bfseries 11}
  (2017) 196} [\href{https://arxiv.org/abs/1707.05326}{{\ttfamily
  1707.05326}}].

\bibitem{Beauchesne:2017yhh}
H.~Beauchesne, E.~Bertuzzo, G.~Grilli Di~Cortona and Z.~Tabrizi,
  \emph{{Collider phenomenology of Hidden Valley mediators of spin 0 or 1/2
  with semivisible jets}},
  \href{https://doi.org/10.1007/JHEP08(2018)030}{\emph{JHEP} {\bfseries 08}
  (2018) 030} [\href{https://arxiv.org/abs/1712.07160}{{\ttfamily
  1712.07160}}].

\bibitem{Beauchesne:2018myj}
H.~Beauchesne, E.~Bertuzzo and G.~Grilli Di~Cortona, \emph{{Dark matter in
  Hidden Valley models with stable and unstable light dark mesons}},
  \href{https://doi.org/10.1007/JHEP04(2019)118}{\emph{JHEP} {\bfseries 04}
  (2019) 118} [\href{https://arxiv.org/abs/1809.10152}{{\ttfamily
  1809.10152}}].

\bibitem{Kar:2020bws}
D.~Kar and S.~Sinha, \emph{{Exploring jet substructure in semi-visible jets}},
  \href{https://doi.org/10.21468/SciPostPhys.10.4.084}{\emph{SciPost Phys.}
  {\bfseries 10} (2021) 084}
  [\href{https://arxiv.org/abs/2007.11597}{{\ttfamily 2007.11597}}].

\bibitem{CMS:2021dzg}
{\scshape CMS} collaboration, \emph{{Search for resonant production of strongly
  coupled dark matter in proton-proton collisions at 13 TeV}},
  \href{https://doi.org/10.1007/JHEP06(2022)156}{\emph{JHEP} {\bfseries 06}
  (2022) 156} [\href{https://arxiv.org/abs/2112.11125}{{\ttfamily
  2112.11125}}].

\bibitem{Schwaller:2015gea}
P.~Schwaller, D.~Stolarski and A.~Weiler, \emph{{Emerging Jets}},
  \href{https://doi.org/10.1007/JHEP05(2015)059}{\emph{JHEP} {\bfseries 05}
  (2015) 059} [\href{https://arxiv.org/abs/1502.05409}{{\ttfamily
  1502.05409}}].

\bibitem{Pierce:2017taw}
A.~Pierce, B.~Shakya, Y.~Tsai and Y.~Zhao, \emph{{Searching for confining
  hidden valleys at LHCb, ATLAS, and CMS}},
  \href{https://doi.org/10.1103/PhysRevD.97.095033}{\emph{Phys. Rev. D}
  {\bfseries 97} (2018) 095033}
  [\href{https://arxiv.org/abs/1708.05389}{{\ttfamily 1708.05389}}].

\bibitem{CMS:2018bvr}
{\scshape CMS} collaboration, \emph{{Search for new particles decaying to a jet
  and an emerging jet}},
  \href{https://doi.org/10.1007/JHEP02(2019)179}{\emph{JHEP} {\bfseries 02}
  (2019) 179} [\href{https://arxiv.org/abs/1810.10069}{{\ttfamily
  1810.10069}}].

\bibitem{Born:2023vll}
S.~Born, R.~Karur, S.~Knapen and J.~Shelton, \emph{{Scouting for dark showers
  at CMS and LHCb}},
  \href{https://doi.org/10.1103/PhysRevD.108.035034}{\emph{Phys. Rev. D}
  {\bfseries 108} (2023) 035034}
  [\href{https://arxiv.org/abs/2303.04167}{{\ttfamily 2303.04167}}].

\bibitem{CMS:2024gxp}
{\scshape CMS} collaboration, \emph{{Search for dark QCD with emerging jets in
  proton-proton collisions at $ \sqrt{s} $ = 13 TeV}},
  \href{https://doi.org/10.1007/JHEP07(2024)142}{\emph{JHEP} {\bfseries 07}
  (2024) 142} [\href{https://arxiv.org/abs/2403.01556}{{\ttfamily
  2403.01556}}].

\bibitem{Cheng:2024hvq}
H.-C.~Cheng, X.-H.~Jiang, L.~Li and E.~Salvioni, \emph{{Dark showers from
  Z-dark Z' mixing}},
  \href{https://doi.org/10.1007/JHEP04(2024)081}{\emph{JHEP} {\bfseries 04}
  (2024) 081} [\href{https://arxiv.org/abs/2401.08785}{{\ttfamily
  2401.08785}}].

\bibitem{Andersson:1997xwk}
B.~Andersson, \emph{{The Lund Model}}, vol.~7, Cambridge University Press
  (1998), \href{https://doi.org/10.1017/9781009401296}{10.1017/9781009401296}.

\bibitem{Carloni:2010tw}
L.~Carloni and T.~Sjostrand, \emph{{Visible Effects of Invisible Hidden Valley
  Radiation}}, \href{https://doi.org/10.1007/JHEP09(2010)105}{\emph{JHEP}
  {\bfseries 09} (2010) 105} [\href{https://arxiv.org/abs/1006.2911}{{\ttfamily
  1006.2911}}].

\bibitem{Carloni:2011kk}
L.~Carloni, J.~Rathsman and T.~Sjostrand, \emph{{Discerning Secluded Sector
  gauge structures}},
  \href{https://doi.org/10.1007/JHEP04(2011)091}{\emph{JHEP} {\bfseries 04}
  (2011) 091} [\href{https://arxiv.org/abs/1102.3795}{{\ttfamily 1102.3795}}].

\bibitem{Bierlich:2022pfr}
C.~Bierlich et~al., \emph{{A comprehensive guide to the physics and usage of
  PYTHIA 8.3}},
  \href{https://doi.org/10.21468/SciPostPhysCodeb.8}{\emph{SciPost Phys.
  Codeb.} {\bfseries 2022} (2022) 8}
  [\href{https://arxiv.org/abs/2203.11601}{{\ttfamily 2203.11601}}].

\bibitem{Knapen:2016hky}
S.~Knapen, S.~Pagan~Griso, M.~Papucci and D.J.~Robinson, \emph{{Triggering Soft
  Bombs at the LHC}},
  \href{https://doi.org/10.1007/JHEP08(2017)076}{\emph{JHEP} {\bfseries 08}
  (2017) 076} [\href{https://arxiv.org/abs/1612.00850}{{\ttfamily
  1612.00850}}].

\bibitem{Strassler:2008bv}
M.J.~Strassler, \emph{{Why Unparticle Models with Mass Gaps are Examples of
  Hidden Valleys}},  \href{https://arxiv.org/abs/0801.0629}{{\ttfamily
  0801.0629}}.

\bibitem{Barron:2021btf}
J.~Barron, D.~Curtin, G.~Kasieczka, T.~Plehn and A.~Spourdalakis,
  \emph{{Unsupervised hadronic SUEP at the LHC}},
  \href{https://doi.org/10.1007/JHEP12(2021)129}{\emph{JHEP} {\bfseries 12}
  (2021) 129} [\href{https://arxiv.org/abs/2107.12379}{{\ttfamily
  2107.12379}}].

\bibitem{Cesarotti:2020uod}
C.~Cesarotti, M.~Reece and M.J.~Strassler, \emph{{Spheres To Jets: Tuning Event
  Shapes with 5d Simplified Models}},
  \href{https://doi.org/10.1007/JHEP05(2021)096}{\emph{JHEP} {\bfseries 05}
  (2021) 096} [\href{https://arxiv.org/abs/2009.08981}{{\ttfamily
  2009.08981}}].

\bibitem{Cesarotti:2020hwb}
C.~Cesarotti and J.~Thaler, \emph{{A Robust Measure of Event Isotropy at
  Colliders}}, \href{https://doi.org/10.1007/JHEP08(2020)084}{\emph{JHEP}
  {\bfseries 08} (2020) 084}
  [\href{https://arxiv.org/abs/2004.06125}{{\ttfamily 2004.06125}}].

\bibitem{CMS:2024nca}
{\scshape CMS} collaboration, \emph{{Search for Soft Unclustered Energy
  Patterns in Proton-Proton Collisions at 13~TeV}},
  \href{https://doi.org/10.1103/PhysRevLett.133.191902}{\emph{Phys. Rev. Lett.}
  {\bfseries 133} (2024) 191902}
  [\href{https://arxiv.org/abs/2403.05311}{{\ttfamily 2403.05311}}].

\bibitem{CMS:2026jia}
{\scshape CMS} collaboration, \emph{{Search for soft unclustered energy
  patterns produced in association with a W or Z boson in proton-proton
  collisions at s=13TeV}},
  \href{https://doi.org/10.1016/j.physletb.2026.140671}{\emph{Phys. Lett. B}
  {\bfseries 879} (2026) 140671}
  [\href{https://arxiv.org/abs/2604.05996}{{\ttfamily 2604.05996}}].

\bibitem{ATLAS:2026fso}
{\scshape ATLAS} collaboration, \emph{{Search for soft unclustered energy
  patterns containing muons in the final state in $pp$ collisions at $\sqrt{s}$
  = 13 TeV with the ATLAS detector}},
  \href{https://arxiv.org/abs/2605.20015}{{\ttfamily 2605.20015}}.

\bibitem{CMS:2026vok}
{\scshape CMS} collaboration, \emph{{Search for soft unclustered energy
  patterns in proton-proton collisions at $\sqrt{s}$ = 13 TeV using data
  scouting}},  \href{https://arxiv.org/abs/2607.09621}{{\ttfamily 2607.09621}}.

\bibitem{Schnedermann:1993ws}
E.~Schnedermann, J.~Sollfrank and U.W.~Heinz, \emph{{Thermal phenomenology of
  hadrons from 200-A/GeV S+S collisions}},
  \href{https://doi.org/10.1103/PhysRevC.48.2462}{\emph{Phys. Rev. C}
  {\bfseries 48} (1993) 2462}
  [\href{https://arxiv.org/abs/nucl-th/9307020}{{\ttfamily nucl-th/9307020}}].

\bibitem{DiPetrillo:2022qsb}
K.F.~Di~Petrillo, J.N.~Farr, C.~Guo, T.R.~Holmes, J.~Nelson and K.~Pachal,
  \emph{{Optimizing trigger-level track reconstruction for sensitivity to
  exotic signatures}},
  \href{https://doi.org/10.1007/JHEP02(2023)034}{\emph{JHEP} {\bfseries 02}
  (2023) 034} [\href{https://arxiv.org/abs/2211.05720}{{\ttfamily
  2211.05720}}].

\bibitem{CMS:2018gwt}
{\scshape CMS} collaboration, \emph{{Measurement and interpretation of
  differential cross sections for Higgs boson production at $\sqrt{s} =$ 13
  TeV}}, \href{https://doi.org/10.1016/j.physletb.2019.03.059}{\emph{Phys.
  Lett. B} {\bfseries 792} (2019) 369}
  [\href{https://arxiv.org/abs/1812.06504}{{\ttfamily 1812.06504}}].

\end{thebibliography}\endgroup

\end{document}